\documentclass{aa}

\usepackage{natbib}
\bibpunct{(}{)}{;}{a}{}{,} 

\usepackage{txfonts}
\usepackage{siunitx}
\usepackage{xurl}
\usepackage{xcolor}
\usepackage{float}
\usepackage{upgreek}

\usepackage{graphicx}   
\usepackage{bm}
\usepackage{amsmath}

\newcommand{\rmn}[1]{\mathrm{#1}}

\defcitealias{Ehlert2023}{E23}
\defcitealias{Jlassi2026b}{J26b}

\usepackage{xpatch}
\usepackage{hyperref}
\hypersetup{
	colorlinks=true,
	breaklinks=true,
	citecolor=blue,
	allcolors=blue,
	frenchlinks=true
}

\makeatletter
\xpatchcmd\NAT@citex
{%
	\@citea\NAT@hyper@{%
		\NAT@nmfmt{\NAT@nm}%
		\hyper@natlinkbreak{\NAT@aysep\NAT@spacechar}{\@citeb\@extra@b@citeb}%
		\NAT@date
	}%
}
{%
	\@citea
	\NAT@nmfmt{\NAT@nm}%
	\NAT@aysep\NAT@spacechar
	\NAT@hyper@{\NAT@date}%
}
{}{}
\xpatchcmd\NAT@citex
{%
	\@citea\NAT@hyper@{%
		\NAT@nmfmt{\NAT@nm}%
		\hyper@natlinkbreak{\NAT@spacechar\NAT@@open\if*#1*\else#1\NAT@spacechar\fi}%
		{\@citeb\@extra@b@citeb}%
		\NAT@date
	}%
}
{
	\@citea
	\NAT@nmfmt{\NAT@nm}%
	\NAT@spacechar\NAT@@open\if*#1*\else#1\NAT@spacechar\fi
	\NAT@hyper@{\NAT@date}%
}
{}{}
\makeatother

\makeatletter
\renewcommand*\aa@pageof{, page \thepage{} of \pageref*{LastPage}}
\makeatother

\graphicspath{}

\begin{document}

\title{The relation between active galaxy nucleus jet, X-ray cavity and radio powers in a self-regulating cool-core cluster}
\titlerunning{The relation between jet, X-ray cavity and radio powers}
    
\author{L\'{e}na Jlassi\inst{1,2}
	\and
	Rainer Weinberger\inst{1}
	\and
	Christoph Pfrommer\inst{1}
	\and
	Maria Werhahn\inst{3}
	\and
	Joseph Whittingham\inst{1}
	\and
	Philipp Girichidis\inst{4}
}

\institute{Leibniz-Institut f\"{u}r Astrophysik Potsdam (AIP), 
	An der Sternwarte 16, D-14482 Potsdam, Germany\\
	\email{ljlassi@aip.de}
	\and
	Institut f\"{u}r Physik und Astronomie, Universit\"{a}t Potsdam, Karl-Liebknecht-Str. 24/25, 14476 Potsdam, Germany
	\and
	Max-Planck-Institut f\"{u}r Astrophysik, Karl-Schwarzschild-Str. 1, 85748 Garching, Germany
	\and
	Universit\"{a}t Heidelberg, Zentrum f\"{u}r Astronomie, Institut f\"{u}r Theoretische Astrophysik, Albert-Ueberle-Str. 2, 69120 Heidelberg, Germany \label{ITA}
} 

\date{\today}

\abstract{
In cool-core galaxy clusters, X-ray cavity observations have been used to probe AGN jet energetics, revealing a sub-linear correlation between cavity power and radio luminosity. We measure the intrinsic jet--radio power relation and assess the accuracy of cavity measurements using a magnetohydrodynamical simulation of a single self-regulated, cool-core cluster with accretion-powered AGN jets. The synthetic radio emission is computed from spatially and spectrally evolved cosmic ray electrons accelerated in the jets using the Fokker-Planck code \textsc{Crest}. We identify X-ray cavities and extract jet and radio powers following observational methods. Cavity measurements recover the mean intrinsic jet and radio powers, but cavity powers exhibit significantly weaker temporal variability compared to the intrinsic jet power, due to cavities being inflated over timescales during which the intrinsic jet power fluctuates, leading to averaging of the underlying distribution. The relation between the intrinsic jet and radio powers extracted from the simulation yields a logarithmic slope of $\beta = 1.19 \pm 0.14$, whereas the cavity-estimated jet and radio powers produce a logarithmic slope of $\beta = 0.44$. We offer an explanation for this sub-linear slope using an illustrative model. We demonstrate that it arises naturally when two tracers of the same underlying quantity are smoothed over different timescales and correlated: cavity powers average the jet power over timescales exceeding the intrinsic jet variability timescale, whereas cavity radio powers respond on the much shorter timescales set by electron cooling. We discuss the applicability of our results to the jet power--radio luminosity relation across systems.
}

\keywords{galaxies: jets -- galaxies: clusters: intracluster medium -- radiation mechanisms: non-thermal -- magnetohydrodynamics (MHD) -- Methods: numerical
}

\maketitle
\nolinenumbers

\section{Introduction}

Cool-core clusters are a subclass of galaxy clusters characterised by particularly dense and cool centres, resulting in central X-ray cooling times shorter than 1~Gyr \citep{Fabian1994, Peterson2006, Cavagnolo2009}. Specifically, the star formation rate is up to two orders of magnitude lower than inferred from X-ray observations in cooling flow clusters \citep{Crawford1999}. Active galactic nucleus (AGN) jets launched by the central supermassive black hole in the brightest cluster galaxy have been invoked to explain this cooling flow problem  \citep{Fabian2012, McNamara2012, Hlavacek-Larrondo2022}.

In many of these cool-core systems, the presence of surface brightness depressions in X-ray images, so-called cavities \citep{Fabian1981, Branduardi-Raymont1981}, provides evidence for the interaction of AGN jets with the intra-cluster medium (ICM). Furthermore, the radio emission is often coincident with the location of these low-density jet-inflated cavities \citep{Pedlar1990, Boehringer1993, McNamara2000} offering insights into the plasma filling these regions of the ICM.

The volume and surrounding pressure of these X-ray cavities can be used to infer the internal energy and work done on the ICM by these structures \citep{Gull1973, Churazov2000}. Combined with estimates of these cavities' ages, this provides quantitative measurements of the power provided by AGN jets. The observed correlation between cavity power and the host system's X-ray cooling luminosity highlights the self-regulated nature of AGN feedback, which appears to supply the energy needed to offset radiative cooling losses in the ICM \citep{Rafferty2006, Dunn2006, Hlavacek-Larrondo2012, Hlavacek-Larrondo2015, Olivares2023}, without overheating the cool-core cluster \citep{Pfrommer2012}.

A large fraction of these cavities is filled with radio synchrotron-emitting plasma originating from the jets \citep{McNamara2000}, indicating the presence of cosmic ray (CR) electrons interacting with magnetic fields, and likely a non-radiating component in the form of CR protons \citep{Dunn2004, Birzan2008, Croston2018}. Since both X-ray cavities and radio lobes originate from the same jets, a correlation between them is expected, suggesting that radio power could, at least in a statistical sense, serve as a proxy for jet power \citep{Willott1999}. This relation between cavity and radio powers has been investigated in galaxy clusters \citep{Birzan2004, Birzan2008, Kokotanekov2017, Godfrey2016, Timmerman2022, Timmerman2024}, and extended to giant elliptical galaxies \citep{Cavagnolo2010} and galaxy groups \citep{OSullivan2011}. Although X-ray cavity power measurements are typically obtained in dense environments hosting low-power, Fanaroff-Riley (FR) I radio galaxies \citep{Fanaroff1974, McNamara2012}, the method has since been extended to FRII radio galaxies \citep{Daly2012, Godfrey2013}. These studies fit a relation of the form $P_{\rmn{cav}} \propto L_{\rmn{rad}}^\beta$, and generally find a logarithmic slope $0.35 \leq \beta \leq 0.8$ depending on the sampled systems and on whether bolometric or specific radio luminosity (at the observing frequency) is used. However, \citet{Godfrey2016} found that accounting for the mutual luminosity distance $D_{\rmn{L}}$ dependence of both jet power and radio luminosity leads to flatter logarithmic slopes of around 0.3 in samples of FRI cavity systems, and no clear correlation in FRII systems.

The expected scaling between radio and jet power, and its dependence on source type (FRI versus FRII), has been examined with theoretical models \citep{Kaiser1997, Willott1999, Godfrey2016}. Based on cavity identification, these models estimate the lobe power as $P_{\rm{cav}} \propto PV/t$ (where $P$ is the lobe pressure, $V$ is lobe volume and $t$ the characteristic timescale), where the minimum lobe pressure depends on the minimum-energy magnetic field strength and on the synchrotron spectral index $\alpha$, defined via the synchrotron flux density $S\propto \nu^{-\alpha}$ where $\nu$ is the frequency. Assuming a typical spectral index of $\alpha \approx 0.8$, a logarithmic slope of $ \beta \gtrsim 0.5$ is derived for FRI sources provided that lobe dynamics are dictated by buoyancy and that source evolution is therefore independent of jet power \citep[see also][for an alternative model for FRI lobe expansion]{Luo2010}.

While the large number of systems included in cavity-based studies provides useful statistics for constraining how AGN feedback scales with host environment, intrinsic scatter in jet radio luminosity is expected to depend on the host environment itself \citep{Hardcastle2013, Hardcastle2014}. Numerical studies have successfully simulated AGN-jet inflated X-ray cavities \citep[e.g.][]{Dubois2010, Guo2011, Ehlert2018, Ehlert2021, Ehlert2023, Bourne2019, Smith2021, Ohmura2023b}, with some works extending these measurements to multiple clusters from cosmological simulations \citep{Prunier2024, Prunier2025a}. However, no study to date has investigated the intrinsic and cavity-estimated relations between jet and radio power using simulations of AGN-jet regulated cool-core clusters hosting FRI sources. Indeed, a single self-regulating system allows us to establish how jet and radio powers correlate on large timescales (${\sim}\rm{Gyr}$), before extending the analysis to larger samples which inevitably introduce scatter, in part from environmental diversity. This is precisely the gap we aim to address in the present work, by answering the following questions:

\begin{enumerate}
	\item How well do cavity measurements capture the underlying jet and radio powers?
	
	\item What is the intrinsic jet power--radio luminosity relation in a self-regulated cool-core cluster, and how does it compare with its cavity-estimated 	counterpart?
	
	\item Where does the cavity-estimated sub-linear correlation between radio and jet powers originate from?
\end{enumerate}

To investigate these, we analyse a three-dimensional magneto-hydrodynamical (MHD) simulation of an isolated Perseus-like cool-core cluster, which includes a self-regulated AGN jet model with CR proton and electron populations, originally presented and described in \citet{Jlassi2026b}, hereafter \citetalias{Jlassi2026b}. The simulated cluster self-regulates with central entropies and cooling times consistent with observed cool-core clusters \citep{Ehlert2023, Weinberger2026}, and yields synthetic radio images exhibiting realistic Fanaroff-Riley I and disturbed lobe morphologies \citepalias{Jlassi2026b}. In this work, we focus on X-ray and radio emission mocks to investigate the relationship between jet and radio powers.

We present the simulation setup in Sect.~\ref{sec:methods:simulations} followed by the cavity identification procedure in Sect.~\ref{sec:methods:cavity-identification}. In Sect.~\ref{sec:results:comparing-cav-with-true-powers}, we present jet and radio powers estimated with cavity measurements compared to their intrinsic counterpart. In Sect.~\ref{sec:results:relations-jet-radio-powers}, we measure the intrinsic jet power--radio luminosity relation in comparison to the cavity-estimated one. Finally, in Sect.~\ref{sec:results:averaging-timescales-drives-relation}, we investigate what drives the relation obtained from cavity-estimated measurements. We conclude in Sect.~\ref{sec:conclusions}.

\section{Simulations}\label{sec:methods:simulations}

In this study, we analyse the three-dimensional MHD simulation of an isolated Perseus-like cool-core cluster presented in \citetalias{Jlassi2026b}, performed with the moving-mesh code \textsc{Arepo} \citep{Springel2010, Pakmor2013, Pakmor2016a} and employing the AGN jet model of \citet{Weinberger2023}. We summarise the main elements of the simulation below and refer the reader to \citetalias{Jlassi2026b} for full details.

We make use of the electron density radial profile of the Perseus cluster \citep{Churazov2003}, which is initialised in hydrostatic equilibrium with a gravitational potential composed of an NFW cluster halo \citep{Navarro1997} with virial mass $M_{\rmn{200, NFW}} = 8 \times 10^{14} \, \rmn{M}_\sun$, radius $R_{\rmn{200,NFW}} = 2$ Mpc and concentration parameter 5 \citep{Reiprich2002}, and a central galaxy with mass $M_{\rmn{200, ISO}} = 2.4 \times 10^{11}  \, \rmn{M}_\sun$ and radius $R_{\rmn{200,ISO}} = 15$~kpc \citep{Mathews2006}, which is assumed to follow an isothermal density profile. The initial conditions include turbulent magnetic fields and temperature fluctuations, both of which follow a Kolmogorov spectrum on scales smaller than $k_\rmn{inj} = (37.5 \rmn{\,kpc})^{-1}$, and white noise on larger scales. We model cooling and star formation following IllustrisTNG \citep{Springel2003, Pillepich2018, Vogelsberger2013}, where radiative cooling is modelled above temperatures of $10^4$~K and star formation follows a stochastic process calibrated to the Kennicutt-Schmidt relation.

We place a black hole of mass $M_\rmn{BH} = 4.5 \times 10^9 \, \rmn{M}_{\sun}$ in the centre of the cubic domain with side length 6~Mpc. We model cold accretion onto the black hole, where gas below $2 \times 10^4$~K (including star forming gas) is accreted at a variable rate $\dot{M}_{\rm{cold}}$, which determines the jet power according to
\begin{equation}\label{eq:jet_power}
L_{\rm{jet}} = \eta \dot{M}_{\rm{cold}} c^2,
\end{equation}
where $c$ is the speed of light, and $\eta=0.01$ is an efficiency parameter. This gives rise to a variable jet power over the 2~Gyr simulation runtime. In this work, we restrict our analysis to the maintenance phase of the AGN jets, which begins at around 0.94~Gyr\footnote{The intermittent phase preceding self-regulation is partly due to initial conditions \citep[see][]{Ehlert2023}.}. The jets are set up with a fiducial jet density of $\rho_{\rmn{jet}} = 10^{-28} \,$~g~cm$^{-3}$ (corresponding to an ICM-to-jet density contrast of $\rho_{\rmn{ICM}} / \rho_{\rmn{jet}} \sim 3 \times 10^3-10^4$). Additionally, toroidal magnetic fields are injected by setting the magnetic-to-thermal pressure ratio $X_{B, \rm{jet}} = 0.1$. The jets are launched in a purely bi-directional manner, with no opening angle. The mass resolution of cells in the simulation follows $m_\rmn{target} = m_\rmn{target,0} \exp\left({\frac{r}{100 \,\rmn{kpc}}}\right)$, with  $m_\rmn{target,0} = 1.5 \times 10^6 \, \rmn{M}_\sun$, while jet cells follow stricter refinement criteria in order that we sufficiently resolve jet propagation.

We model CR protons as a relativistic fluid with adiabatic index $\gamma = 4/3$ following \citet{Pfrommer2017}. To accelerate protons in the jets, we use a sub-grid prescription which progressively converts jet thermal energy into CR protons over a timescale of $\tau_{\rmn{inj}} = 10$~Myr -- this procedure as well as its implications on CR electron populations are described in greater detail in \citet{Jlassi2026a}. The converted CR proton energy is determined using the injected jet energy:
\begin{equation}\label{eq:fraction_jet_crp}
E_{\rm{crp}} = \xi_{\rm{crp}} E_{\rm{jet}},
\end{equation}
where $E_{\rm{crp}}$ and $E_{\rm{jet}}$ are the CR proton and jet energies, respectively, and $\xi_{\rm{crp}} = 0.1$ is the jet-to-CR proton energy conversion efficiency.

\subsection{CR electron modelling}

CR electrons are evolved in post-processing using the Fokker-Planck solver \textsc{Crest} \citep{Winner2019, Whittingham2025}. The code computes the spectral evolution of CR electrons along Lagrangian tracer particles, which are included in the MHD simulation and advected with the gas.  These tracer particles record properties of the fluid, allowing \textsc{Crest} to accelerate and cool electron populations based on local conditions. In our simulations, we include tracer particles in the initial conditions and spawn tracer particles inside the jets to trace sites of CR electron acceleration \citepalias{Jlassi2026b}. Specifically, we make use of the sub-grid model for CR proton acceleration (see previous section) to accelerate CR electrons following
\begin{equation}\label{eq:fraction_crp_cre}
\varepsilon_{\rm{cre}} = \xi_{\rm{cre}} \varepsilon_{\rm{crp}},
\end{equation}
where $\xi_{\rm{cre}} = 0.01$ is the CR proton-to-electron energy conversion efficiency. This results in a fraction $10^{-3}$ of the jet energy being converted into (potentially) radio-emitting electrons. At local sites of acceleration, we accelerate CR electrons assuming a power-law with electron injection spectral index $\alpha_{\rmn{inj}} = 2.2$ for the one-dimensional distribution function $f^{1\rmn{D}} \propto p^{-\alpha_{\rmn{inj}}}$. This corresponds to a radio spectral index of $\alpha = (\alpha_{\rm{inj}} - 1) /2 = 0.6$, as is typically observed in radio lobes \citep[e.g.][]{Murgia2011, Kolokythas2015, Shulevski2017, Mahatma2023}.

For each tracer particle, the one-dimensional CR electron distribution function $f(p)$, where $p = |\bm{P}| / (m_\rmn{e} c)$ is the normalised momentum and $m_{\rmn{e}}$ is the electron mass, is evolved by \textsc{Crest} and shaped by sub-grid acceleration events, Coulomb collisions, bremsstrahlung, inverse Compton off the cosmic microwave background photon energy density field at  $z = 0$, and synchrotron losses, as well as adiabatic changes and mixing. We point the reader to \citet{Jlassi2026a} for a detailed description of the prescription used to accurately model mixing in simulations of light jets in a dense environment. Furthermore, we presented CR electron spectra and their associated synchrotron radio spectra resulting from our self-regulated AGN jets in \citetalias{Jlassi2026b}; we point the reader to that work for a detailed spectral analysis. In this study, we focus more broadly on jet and radio powers.

\subsection{Radio synchrotron emission}

We compute synchrotron emission using the \textsc{Crayon+} code \citep[see Appendix A.1 in][for a detailed description]{Werhahn2021c}. The distribution function $f(p)$ evolved with \textsc{Crest} is used to compute the instantaneous synchrotron emissivity according to
\begin{equation}
j_\nu = E \frac{\rmn{d}N_\gamma}{\rmn{d}\nu \rmn{d}V \rmn{d}t} = \frac{\sqrt{3} e^3 B_\perp}{m_\rmn{e} c^2} \int^\infty_0 f(p) F(\nu / \nu_\rmn{c}) \, \rmn{d}p,
\end{equation}
where $E$ is the energy of $N_\gamma$ photons, $V$ is the unit volume, $t$ is the unit time, $e$ is the elementary charge, $B_\perp$ is the magnetic field perpendicular to the line of sight, and  $\nu_{\rmn{c}}= 3 e B_\perp \gamma^2 / (4 \pi m_\rmn{e} c)$ is the critical frequency where $\gamma = \sqrt{1+ p^2}$ is the electron Lorentz factor. The dimensionless synchrotron kernel $F(\nu / \nu_\rmn{c})$, is computed efficiently using an analytical approximation following \citet{Aharonian2010}.

To produce mock radio observations, we integrate $j_\nu$ along a line of sight $l = 340$~kpc centred on the cluster to obtain the radio synchrotron intensity $I_\nu$ (in units of erg~s$^{-1}$~Hz$^{-1}$~cm$^{-2}$~sr$^{-1}$)
\begin{equation}
I_\nu = \frac{1}{4 \pi} \int^l_0 j_\nu \,\rmn{d}s.
\end{equation}
The bolometric radio luminosity is calculated according to
\begin{equation}
L_{\rm{radio}} = 4 \pi \int_{\nu_1}^{\nu_2} L_{\nu}(\nu) \, \rmn{d}\nu,
\label{eq:bolometric_radio}
\end{equation}
where $L_{\nu} = \int I_\nu \, \rmn{d}A$ is the radio luminosity in $\rmn{erg \, s}^{-1} \, \rmn{Hz}^{-1} \,{\rmn{sr}}^{-1}$ integrated over the image area (or cavity area) and $\nu_1 = 10$~MHz and $\nu_2=10$~GHz are the integration bounds typically used in similar works to calculate the bolometric radio luminosity \citep{Birzan2008, OSullivan2011}.

\subsection{X-ray thermal bremsstrahlung emission}

In this study, we identify jet-inflated cavities in X-ray intensity maps. We compute the band-integrated X-ray emissivity in a single cell due to thermal bremsstrahlung emission via \citep{Rybicki1986}
\begin{align}
	\label{eq:Lambda_xray}
	 j_{\rmn{ff}} = \frac{2^5\uppi e^6}{3 m_\mathrm{e} c^3h} \left(\frac{2\uppi}{3 k_\mathrm{B} m_\mathrm{e}}\right)^{1/2} \left(\mathrm{e}^{-E_\mathrm{low}/k_\mathrm{B}T}-\mathrm{e}^{-E_\mathrm{high}/k_\mathrm{B}T}\right) \nonumber \\
	 \times ~~ k_\mathrm{B}T^{1/2} n_\mathrm{e} \sum_s \bar{g}_{\mathrm{B},\,s} Z_s^2 n_\mathrm{s} .
\end{align}
Here, $k_\mathrm{B}$ is Boltzmann's constant, $T$ is the temperature, $h$ is Planck's constant, and $E_\mathrm{low}=0.2$~keV ($E_\mathrm{high}=10$~keV) are the lower (upper) limit in X-ray photon energy that match the \textit{Chandra} energy band response \citep{Weisskopf2000}. The contribution from each ion species to the emissivity, denoted by subscript $s$, depends on ion number density $n_s$, the nuclear charge number $Z_s$ and the frequency-and-temperature averaged Gaunt factor, $\bar{g}_{\mathrm{B},\,s}$. We assume a fully ionised hydrogen-helium plasma of primordial composition, with $n_\mathrm{He}/n_\mathrm{H} = 0.079$, and adopt a species-independent Gaunt factor $\bar{g}_{\mathrm{B},\,s}=1.3$. Under this approximation, the electron number density reduces to $n_\mathrm{e}= \sum_s Z_s n_\mathrm{s} = 1.158 \, n_\mathrm{H}$.
X-ray intensity maps (in units of erg cm$^{-2}$~s$^{-1}$) are obtained by integrating along the same line of sight ($l = 340$~kpc) as used in the radio emission maps. Though we do not apply any further mocking procedures beyond this, we note that our fixed projection direction and depth imply that projection effects are inherently present in our cavity measurements. We describe the cavity identification procedure in the following section.

\section{Cavity identification}\label{sec:methods:cavity-identification}

\begin{figure*}[ht]
	\centering
	\includegraphics[width=2.\columnwidth]{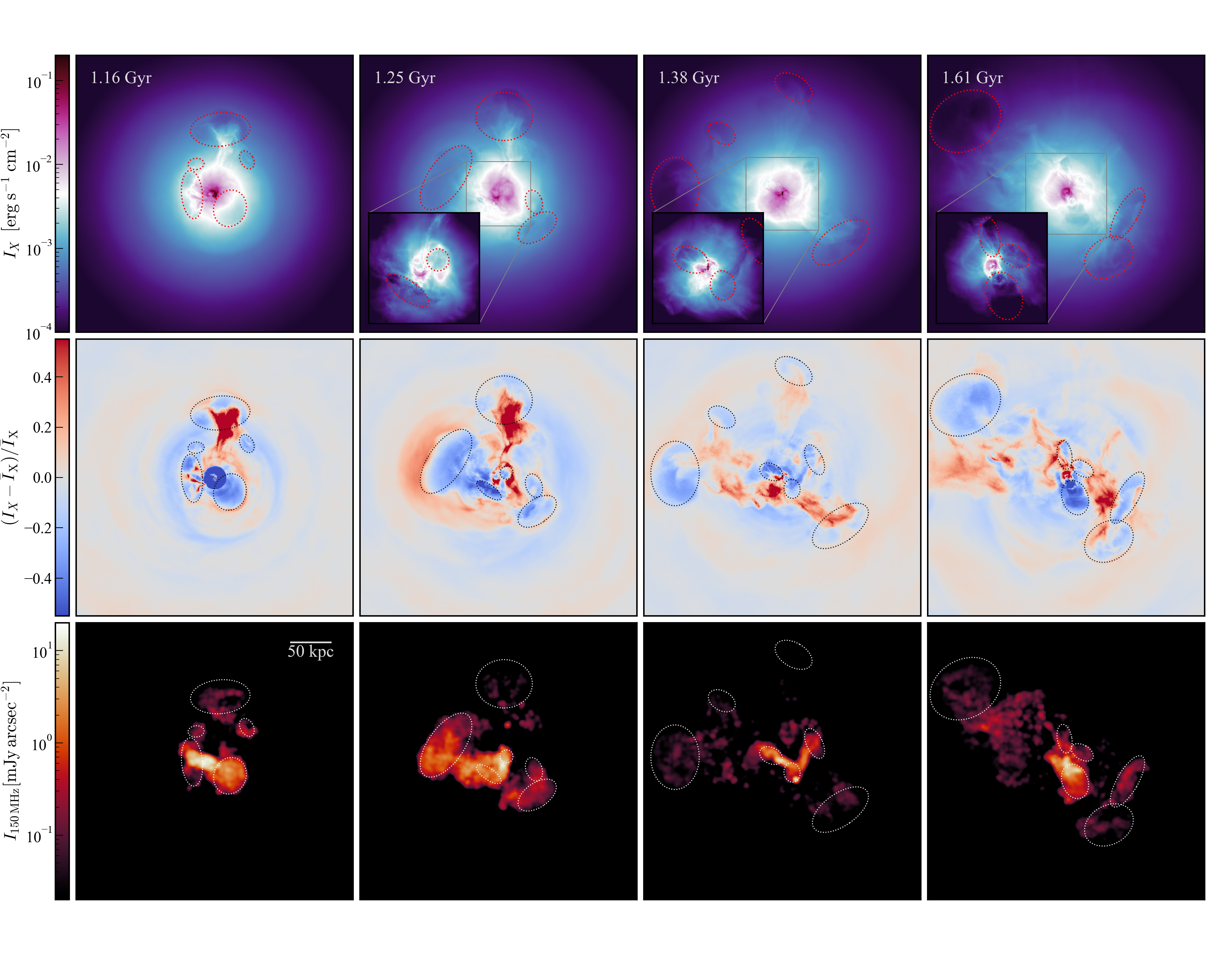}
	\caption{Multi-epoch X-ray and radio intensity maps, with the cavities identified shown as ellipses.
	\textit{Top}: X-ray intensity maps in the \textit{Chandra} band (0.2~keV to 10~keV) on which cavities were identified. Insets show the cluster core with a clipped colourbar minimum ($2\times10^{-3}~\rmn{erg}~\rmn{s}^{-1}~\rmn{cm}^{-2}$) to improve the visibility of cavities in the brighter core.
    \textit{Middle}: X-ray residual maps computed at each pixel by subtracting the azimuthally averaged radial profile of the X-ray intensity $\bar{I}_{\rmn{X}}$. 
	\textit{Bottom}: Radio intensity maps at 150~MHz obtained from CR electron spectra temporally and spatially evolved using the Fokker-Planck solver \textsc{Crest}. The emission is smoothed with a beam of full-width half-maximum (FWHM) 4~kpc.
	X-ray cavities are generally spatially coincident with the radio emission. Due to the complex radio morphologies obtained (see \citetalias{Jlassi2026b}), radio lobes are not always clearly separable into distinct regions. For this reason, we perform the cavity identification procedure only on the X-ray images, and extract radio properties from the cavity-delimited regions.}
	\label{fig:xray_radio_maps}
\end{figure*}

To identify X-ray cavities, we visually inspect our X-ray intensity maps, some examples of which are shown in Fig.~\ref{fig:xray_radio_maps}. Manual cavity identification on exposure-corrected, unsmoothed X-ray images has been the standard approach in similar studies \citep{Birzan2004, Diehl2008, Cavagnolo2010, Prunier2024}. Unsharp masks, which increase contrast and sharpness of X-ray observations, are sometimes used in combination with X-ray intensity maps to visually identify X-ray cavities \citep{Shin2016, Kokotanekov2017, Prunier2024}. However, a weakness of unsharp masked images lies in the choice of the smoothing length used: a chosen smoothing kernel can highlight cavities of a given size, but artificially hide smaller cavities \citep[this effect is illustrated for NGC 5044 in][]{Dong2010}. This also makes the precise determination of the cavity size difficult. Lastly, $\beta$-modelling is also used and consists of dividing the raw X-ray image using a $\beta$-model fitted to the X-ray surface brightness.

In all cases, the X-ray image itself is a central component of the visual cavity identification. Automated cavity detection tools have been developed, see \citet{Plsek2023}. The complex and irregular shapes of cavities obtained in our simulations, particularly at large cluster-centric distances where cavities can be disrupted by vortex flows, made this automated identification procedure more unreliable than the visual identification: in Fig.~\ref{fig:xray_radio_maps}, the northernmost cavity at 1.38~Gyr illustrates this: it appears split into multiple components by denser, uplifted gas. To confirm our cavity identification performed on X-ray intensity maps, we constructed X-ray residual maps, given by $(I_{\rmn{X}} - \bar{I}_{\rm{X}})/\bar{I}_{\rm{X}}$, where $I_{\rmn{X}}$ is the X-ray intensity in each pixel, and $\bar{I}_{\rm{X}}$ is the azimuthally averaged X-ray radial profile. This procedure is analogous to the $\beta$-modelling approach previously mentioned. These residual maps are shown in the middle row of Fig.~\ref{fig:xray_radio_maps}, where blue regions correspond to a decrease in the X-ray intensity relative to the average X-ray intensity at a given radius, confirming the locations of the cavities identified using X-ray emission maps.

We perform this identification procedure at snapshots every ${\sim}50$~Myr. During this procedure, we superpose ellipses onto the identified cavities by adjusting four parameters: the cavity centre $(x_\rmn{c}, y_\rmn{c})$, semi-major and semi-minor axes $a$ and $b$, respectively, and the angle $\theta$ of the semi-major axis of the ellipse relative to the horizontal plane. The projected radial distance of the cavity centre is found as $R_{\rmn{cav}} = \sqrt{x^2_\rmn{c} + y^2_\rmn{c}}$. The cavity area and volume are then given by $A_{\rmn{cav}} = \pi a b$ and $V_{\rmn{cav}} = 4 \pi a b^2 /3$, where the cavity depth is assumed to be equal to the semi-minor axis $b$. Although a three-dimensional reconstruction of the true cavity volumes could in principle be performed, we chose to analyse projected cavity structures to make the comparison with observations more meaningful. The cavity identification and its associated measurements performed here aim to capture the methods underlying cavity measurements to compare them with their simulation counterpart, rather than study specific biases associated with X-ray observations.

The cavity power has traditionally been used as a proxy for the underlying jet power responsible for inflating these structures. We estimate the cavity enthalpy as \citep{Gull1973, Churazov2000, Rafferty2006}
\begin{equation}
E_{\rmn{cav}} = \frac{\gamma_{\rmn{cav}}}{\gamma_{\rmn{cav}} - 1} P V_{\rmn{cav}}
\label{eq:Ecav}
\end{equation}
where $\gamma_{\rmn{cav}}$ is the adiabatic index of the gas filling the cavity. In observational studies, the radial temperature $T$ and density $n$ are obtained from X-ray spectra extracted in circular annuli centred on the cluster and deprojected assuming spherical symmetry \citep{Birzan2004}. The pressure in each annulus is then calculated using $P = n k_{\rmn{B}}T$. Here, we do not perform detailed mocking of X-ray spectra, and set $P = P_{\rmn{th, X}}\,(R = R_{\rmn{cav}})$ as the X-ray luminosity weighted thermal pressure of the ICM at the cavity's radial position. Equation~\eqref{eq:Ecav} assumes that the jet-inflated bubbles are in pressure equilibrium with the surrounding ICM at the radial position of the cavity.  We adopt a non-relativistic filling of $\gamma_{\rmn{cav}} = 5/3$, appropriate for our thermally dominated jet-inflated cavities; we present supporting evidence for this choice in Appendix~\ref{appendix:bubble-filling}. 

The cavity power is given by
\begin{equation}
P_{\rmn{cav}} =  \frac{E_{\rmn{cav}}}{t_{\rmn{cav}}}
\label{eq:Pcav}
\end{equation}
where $t_{\rmn{cav}}$ can be estimated in three different ways. The sound crossing time is given by
\begin{equation}
\label{eq:t-sound}
t_{\rmn{sound}} = R_{\rmn{cav}} \sqrt{\frac{\mu m_{\rmn{p}}}{\gamma_{\rmn{ICM}} k_{\rmn{B}} T}}
\approx 36~\rmn{Myr} \left(\frac{R_{\rmn{cav}}}{30~\rmn{kpc}}\right)
\left(\frac{k_{\rmn{B}}T}{2.5~\rmn{keV}}\right)^{-1/2}
\end{equation}
where $\mu = 0.588$ is the mean molecular weight assuming the ICM to be a fully ionised primordial gas, $m_{\rmn{p}}$ is the proton mass, $\gamma_{\rmn{ICM}} = 5/3$ is the adiabatic index of the ICM, and $T = T_{\rmn{X}}\,(R = R_{\rmn{cav}})$ is the X-ray luminosity weighted temperature of the ICM at the radial position of the cavity. The buoyancy timescale is estimated as 
\begin{equation}
\label{eq:t-buoy}
t_{\rmn{buoy}} = R_{\rmn{cav}} \sqrt{\frac{C S_{\rmn{cav}}}{2 g V_{\rmn{cav}}}}
\approx 63~\rmn{Myr} \left(\frac{R_{\rmn{cav}}}{30 ~\rmn{kpc}}\right)^{3/2}\left(\frac{a}{15 ~\rmn{kpc}}\right)^{-1/2}
\end{equation}
where $C = 0.75$ is the drag coefficient \citep{Churazov2001}, $S_{\rmn{cav}} = \pi b^2 $ is the cavity cross section, and $g = 2 \sigma^2 /  R_{\rmn{cav}}$ is the gravitational acceleration estimated using the observed stellar velocity dispersion of the central galaxy in the Perseus cool-core cluster, $\sigma = 247 \, \rmn{km\,s}^{-1}$ \citep{Heckman1985, Rafferty2006, Sani2018}, assuming a singular isothermal sphere which is appropriate for the central parts of galaxy clusters. Finally, the refill timescale is estimated as
\begin{equation}
\label{eq:t-refill}
t_{\rmn{refill}} = 2 \sqrt{\frac{r_{\rmn{cav}}}{g}}
\approx 100~\rmn{Myr} \left(\frac{R_{\rmn{cav}}}{30 ~\rmn{kpc}}\right)^{1/2}\left(\frac{a}{15 ~\rmn{kpc}}\right)^{1/4}\left(\frac{b}{7.5 ~\rmn{kpc}}\right)^{1/4},
\end{equation}
where $r_{\rmn{cav}} = \sqrt{ab}$ is the approximate cavity radius. Using values $(R, a, b) = (30, 15, 7.5)$~kpc, we obtain $t_{\rmn{sound}} < t_{\rmn{buoy}} < t_{\rmn{refill}}$. This ordering is generally consistent with the distribution of cavity timescales of our entire cavity sample, as well as observed cavity samples \citep{Birzan2004}, although there is an overlap at larger radial positions between the buoyancy and refill timescales. We present and discuss the full distribution of cavity timescales in Appendix~\ref{appendix:cavity-timescales}.

The energy, timescales, and power of each cavity are computed individually from the properties of the corresponding ellipse. At a given epoch, the cavity power $P_{\rmn{cav}}$ -- the observational counterpart to the intrinsic jet power $P_{\rmn{jet}}$ -- is obtained by summing the powers of all individual cavities identified at that epoch, following standard practice in the literature \citep{Birzan2008}.

The intrinsic, true jet power $P_{\rmn{jet}}$ at an individual snapshot is computed using the total energy injected since the last snapshot, divided by the time interval between snapshots of around 15~Myr. Additionally, at each snapshot we have access to the instantaneous jet power inferred from the current accretion rate via Eq.~\eqref{eq:jet_power}. While the intrinsic jet power represents an average over 15~Myr intervals, the instantaneous jet power sampled at a given snapshot effectively constitutes a random draw from this distribution. We therefore quantify the difference between the two estimates by computing their standard deviation in log-space, $\sigma = \mathrm{std}\left(\log_{10} P_{\rmn{jet}} - \log_{10} P_{\rmn{jet, inst}}\right),$ which we adopt as a symmetric variability in log-space on the intrinsic jet power (see Sect.~\ref{sec:results:relations-jet-radio-powers}).

As illustrated in Fig.~\ref{fig:xray_radio_maps}, our simulation produces complex, disturbed jet-inflated radio lobes \citepalias[see][for a more detailed description of the obtained radio morphologies]{Jlassi2026b}, making the identification of radio bubble counterparts to the X-ray cavities highly challenging. For instance, in the X-ray and radio maps at 1.25~Gyr, multiple cavities are visible in the vicinity of the AGN, yet some of the corresponding radio emission appears as a single connected region including the two cavities in the zoom-in region as well as the large cavity left of the centre. We therefore use the locations and areas of the X-ray identified cavities to extract radio properties directly.

\begin{figure}[ht]
	\centering
	\includegraphics[width=1.\columnwidth]{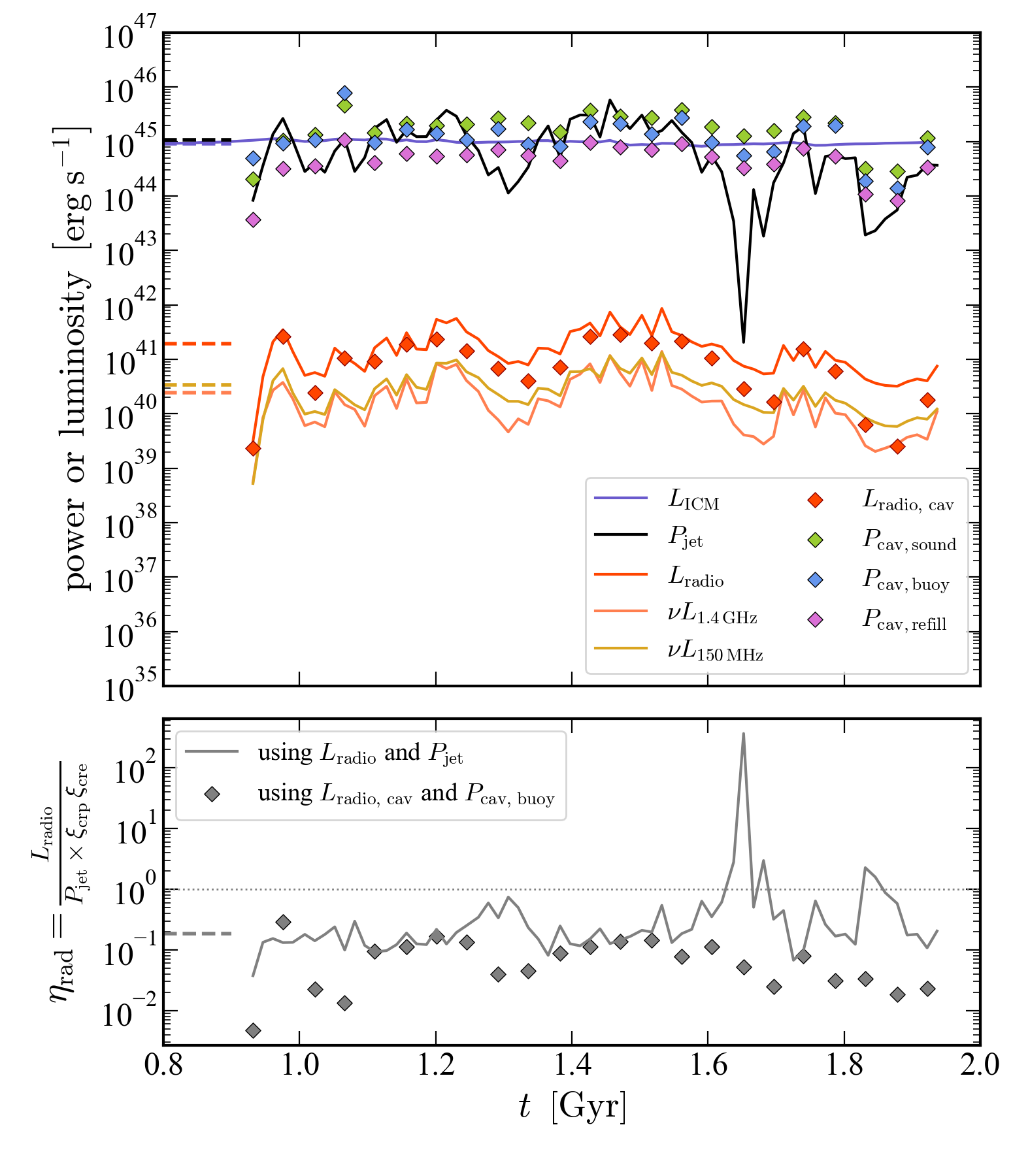}
	\caption{Top: Time evolution of intrinsic jet and bolometric radio luminosities (solid black and red lines, respectively) in comparison with their observational counterparts (diamond symbols) estimated from cavity measurements. The ICM X-ray cooling luminosity is shown as a solid blue line, and specific radio luminosities at 150~MHz and 1.4~GHz are shown as solid gold and orange lines, respectively. Dashed coloured lines on the left indicate mean values of the quantities shown with solid lines. Bottom: Radiative efficiency scaled by our jet-to-electron energy conversion efficiency $\xi_{\rm{crp}} \xi_{\rm{cre}} = 0.001$. The gray dashed line indicates the median of the solid gray line. Cavity-estimated jet powers exhibit significantly smaller fluctuations compared to the underlying jet power. Cavity-estimated bolometric radio luminosities trace the fluctuations of the underlying radio luminosity.}
	\label{fig:time_evolution_true_vs_measured_quantities}
\end{figure}

For each cavity, we compute the bolometric radio luminosity (Eq.~\ref{eq:bolometric_radio}) from the radio spectrum enclosed within the cavity area. Following the same approach as for the cavity power, the cavity radio luminosity $L_{\rmn{radio, \, cav}}$ -- the observational counterpart to the intrinsic radio luminosity $L_{\rmn{radio}}$ -- shown as red diamond symbols in Fig.~\ref{fig:time_evolution_true_vs_measured_quantities}, is obtained by summing the individual cavity radio luminosities at each epoch. The intrinsic bolometric radio luminosity $L_{\rmn{radio}}$ is computed from the radio spectrum of the entire image.

\section{Comparing cavity measurements with true jet and radio powers}\label{sec:results:comparing-cav-with-true-powers}

\subsection{Cavity finding in X-ray and radio maps}\label{subsec:results:cavity-finding}

The radio and X-ray emission mocks shown at four epochs in Fig.~\ref{fig:xray_radio_maps} confirm that our simulated synchrotron radio emitting lobes \citepalias{Jlassi2026b} are mostly spatially coincident with the locations of X-ray cavities, as is observed in real systems \citep{Birzan2008, Timmerman2022}. The radio emission decreases significantly in some of the older cavities at large radii due to the old, cooled radio-emitting electrons filling them. We obtain a total of 110 cavities, with cluster-centric positions ranging from 1~kpc\footnote{Although such a small radial position seems unlikely due to the AGN sitting at the centre of the cluster, this is possible due to projection effects of the cavities inflated by our jets, the latter which are heavily deflected -- see \citetalias{Jlassi2026b} for more details.} to around 150~kpc. As mentioned in Sect.~\ref{sec:methods:cavity-identification}, due to the complexity of our radio morphologies, our cavity-estimated jet and radio powers are based on cavity identifications performed in X-ray maps. We show in Appendix~\ref{appendix:xray-identification-impact-radio} that despite this, the radio emission extracted from our X-ray cavity identifications follows the underlying radial distribution of the total radio luminosity at radii greater than 25~kpc accurately, and slightly underpredicts the radio luminosity at smaller radii.

\subsection{Time evolution of jet and radio luminosities}\label{subsec:results:time-evol-jet-radio-lum}

We now investigate the temporal evolution of jet and radio powers in Fig.~\ref{fig:time_evolution_true_vs_measured_quantities} by comparing the intrinsic quantities extracted from the simulation (solid lines) with cavity-based estimates sampled every 50~Myr (diamond symbols). Cavity power measurements are shown in three colours, each corresponding to a different timescale used in the power estimation (see Eq.~\ref{eq:Pcav}). The bottom panel shows the radiative efficiency of the jets.

We first focus on quantities extracted from the simulations. The jet power displays fluctuations throughout and oscillates between $10^{41} \, \rmn{erg} \, \rmn{s}^{-1}$ and nearly $10^{46} \, \rmn{erg} \, \rmn{s}^{-1}$. The ICM cooling luminosity\footnote{Computed from the X-ray intensity in the cubic analysis box of side 340~kpc.} is nearly constant throughout, with an average of around $7 \times 10^{44} \, \rmn{erg} \, \rmn{s}^{-1}$ (dashed blue line), highlighting the stable thermodynamic state of the cool-core cluster \citep{Ehlert2023}. Furthermore, the mean X-ray cooling luminosity is nearly identical to the average jet power of around $10^{45} \, \rmn{erg} \, \rmn{s}^{-1}$ (dashed black line), confirming that the jet power is providing sufficient energy to offset cooling losses of the thermal gas in the cluster. Nevertheless, the jet power displays strong fluctuations and a considerable scatter, deviating from the ICM cooling luminosity by nearly an order of magnitude in excess (e.g. at ~1.45 Gyr) and by more than an order of magnitude in deficit (e.g. at ~1.65 or 1.8 Gyr).

The bolometric radio luminosity and specific 150~MHz and 1.4~GHz luminosities follow the jet power evolution closely and with almost no delay for most of its evolution. Exceptions occur at around 1.3~Gyr, 1.65~Gyr and 1.8~Gyr, where the jet power decreases and stays low over a couple hundred Myr, while the bolometric radio luminosity stays on a floor value. This difference in behaviour is visible in the radiative efficiency $\eta_{\rm{rad}}$ in the bottom panel which increases above the median value of around  $2\times 10^{-1}$ at these times due to the jet power decreasing more than the radio luminosity. This can be explained by the time variability of the jet being shorter than CR electron cooling timescales. Indeed, while the jet power displays a time variability limited to 15~Myr due to the snapshot output frequency, radio-emitting CR electrons on the other hand, can cool on longer timescales. In \citetalias{Jlassi2026b}, we showed that electrons as old as 100~Myr can contribute to the 150--1.4~GHz band in magnetic fields of 1--50~$\mu$G that are present in our cool-core cluster. This smoothing effect caused by CR electron cooling timescales additionally explains why the 150~MHz specific luminosity drops less steeply than the 1.4~GHz luminosity at these epochs: synchrotron cooling times are shorter at higher frequencies and hence cause a faster decrease in specific radio luminosity. Furthermore, the qualitative evolution of the 150~MHz luminosity closely tracks that of the bolometric radio luminosity, making it a more reliable tracer of the latter than the 1.4~GHz luminosity. The normalisation offset between bolometric and specific luminosities --~the bolometric correction~-- is due to the bolometric radio luminosity encoding information from the entire spectrum, whereas specific luminosities capture only a narrow frequency window of the total emission.

Factoring out our chosen jet-to-electron energy conversion efficiency of $\xi_{\rm{crp}} \xi_{\rm{cre}} = 10^{-3}$, we obtain a radiative efficiency using the intrinsic jet and radio powers which oscillates around a median of  $2\times 10^{-1}$. A conversion of jet to radio power with no losses would lead to $L_{\rmn{radio}} = \xi_{\rm{crp}} \xi_{\rm{cre}} P_{\rmn{jet}}$ (i.e., $\eta_{\rmn{rad}} =1$). Indeed, in \citet{Jlassi2026a}, we confirmed that our CR acceleration algorithms reliably convert the expected fractions of jet energy to CR proton and electron energies (see their Fig.~5). The simulation used in this study yields magnetic field strengths of around 1~--~50~$\mu$G \citepalias{Jlassi2026b} and uses a cosmic microwave background energy density at redshift zero, equivalent to a magnetic field of $3.2 \,\mu$G: synchrotron losses thus generally dominate over inverse Compton losses. We hypothesise that the median radiative efficiency of $2\times 10^{-1}$ originates from losses due to Coulomb collisions, adiabatic effects, or both, and defer a more detailed study to future work. This value of $2\times 10^{-1}$ thus acts as an upper limit on the maximum radiative efficiency possible when all appropriate CR electron loss terms are modelled. Overall, this provides a way to infer the jet power from the bolometric radio luminosity in our simulations, with $P_{\rmn{jet}} \approx 5000 \, L_{\rmn{radio}}$ offering a reasonable estimate. Furthermore, this median radiative efficiency of $2\times 10^{-4}$ (with the inclusion of the jet-to-electron energy conversion efficiency) is within observed radiative efficiencies\footnote{We note that the radiative efficiency is sometimes expressed as $P_{\rmn{cav}} / L_{\rmn{radio}}$, which is the inverse of our definition.} between $10^{-5}$ and $10^{-1}$, which vary greatly across real sources \citep{Birzan2008}.

We now examine cavity-estimated jet and radio powers in comparison to their true counterpart. To order of magnitude, cavity power measurements match the underlying jet power, with powers estimated using the sound timescale nearly always being the largest and those estimated using the refill timescale being the smallest (see Eqs.~\ref{eq:t-sound},~\ref{eq:t-buoy}, and ~\ref{eq:t-refill}) -- this ordering is in accordance with what is found in observed cavity samples \citep{Birzan2004}. We show the distribution of timescales obtained from our cavity sample in Appendix~\ref{appendix:cavity-timescales}. Similarly, the bolometric radio power $L_{\rmn{radio, \, cav}}$ estimated from cavity measurements generally recovers the underlying radio power. 

Nonetheless, a significant difference in qualitative evolution exists between cavity-estimated jet and radio powers. Indeed, cavity powers display significantly less variability in comparison with the underlying jet power. For example, between around 1.2 and 1.3~Gyr, when the jet power decreases by almost two orders of magnitude, the cavity power stays nearly constant. This is a consequence of averaging: at a single epoch, the cavity power contains information averaged over larger timescales than the underlying jet power. This averaging can be explained by cavities being inflated over timescales during which the intrinsic power varies -- that is, a single cavity cannot capture the range of jet powers occurring during its inflation and instead averages over them. Another effect, although secondary, is the summation over cavities at different radii at each epoch. The identification of cavities performed across the time duration of 1~Gyr naturally leads to individual cavities being identified at different epochs as they rise buoyantly in the cluster atmosphere. Effectively, this means that different epochs of the jet power are included in a single measurement, which spreads the jet power injected in cavities over longer timescales.

Cavity-estimated radio powers follow the amplitude of oscillations of the underlying bolometric radio luminosity much more accurately. For example, between around 1.2 and 1.3~Gyr, the decrease in bolometric radio luminosity is captured by cavity-estimated radio measurements, which decrease by the same amplitude. This is in contrast to the behaviour of cavity powers described above, and is due to sufficiently short CR electron cooling timescales. Nonetheless, cavity-estimated bolometric radio luminosities miss some of the radio power located outside the identified cavities, as discussed in Appendix~\ref{appendix:xray-identification-impact-radio}. As a consequence, the cavity-estimated radiative efficiency also underpredicts the radiative efficiency measured using intrinsic quantities.

In conclusion, while the variability of cavity powers occurs on larger timescales than the true jet power, the variability of cavity-estimated radio powers occurs on similar timescales to the true radio power. We will come back to this in Sect.~\ref{sec:results:averaging-timescales-drives-relation}.

\begin{figure*}[ht]
	\centering
	\includegraphics[width=2.\columnwidth]{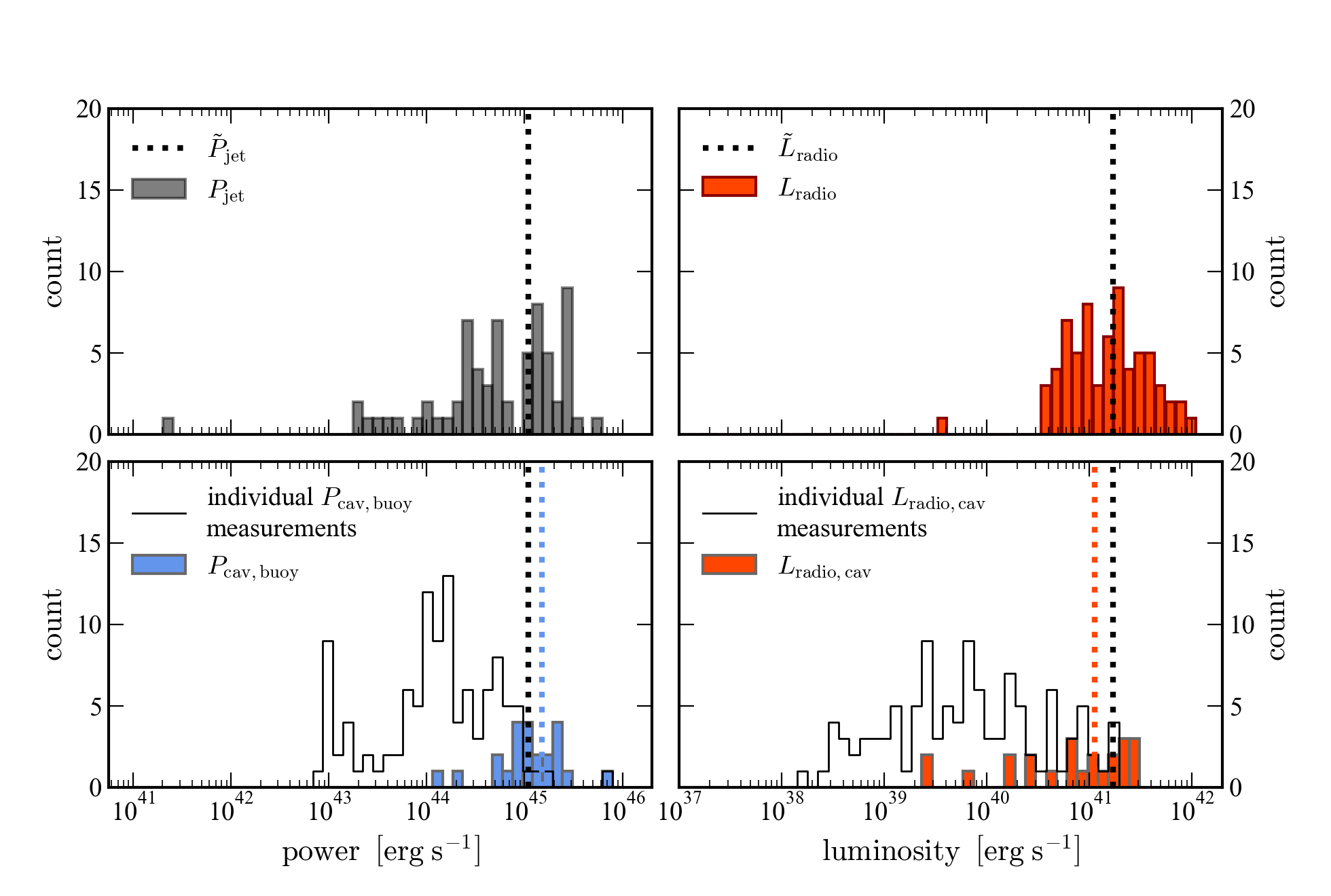}
	\caption{Histograms comparing the intrinsic jet and radio luminosities with their
		observational counterparts derived from cavity measurements.
		\textit{Top row:} Intrinsic jet power (left) and radio power (right).
		\textit{Bottom row:} X-ray cavity-estimated jet power that adopt the buoyancy rise time (left) and corresponding radio power (right).
		Coloured histograms correspond to cavity measurements summed within each epoch. Black histograms show individual cavity measurements separately. Dotted coloured lines indicate the
		mean of the measured cavity quantities; dotted black lines reproduce the intrinsic
		means $\tilde{P}_{\rmn{jet}}$ and $\tilde{L}_{\rmn{radio}}$ from the top row for reference.
		Although X-ray based cavity measurements recover the mean intrinsic powers well, they fail to capture the extremes of the underlying power distributions.
	}
	\label{fig:histograms_true_vs_measured_quantities}
\end{figure*}

\subsection{Statistical analysis of jet and radio luminosities}
\label{subsec:results:statistical-behaviour-jet-radio-lum}

We now turn to a statistical comparison of the intrinsic jet and radio luminosities against their cavity-based estimates, shown in Fig.~\ref{fig:histograms_true_vs_measured_quantities}. We construct histograms of the quantities shown in Fig.~\ref{fig:time_evolution_true_vs_measured_quantities}.

The left panels show histograms of the intrinsic jet power (top) and the cavity-estimated jet power (bottom), where we present only the buoyancy timescale as it yields a mean closest to the average intrinsic jet power -- the histograms of cavity powers constructed with all three timescales are shown in Fig.~\ref{fig:histograms_all_timescales}. The jet power has an average of around $1 \times 10^{45} \, \rmn{erg} \, \rmn{s}^{-1}$ and spans five orders of magnitude from around $10^{41}\, \rmn{erg} \, \rmn{s}^{-1}$ to nearly $10^{46}\, \rmn{erg} \, \rmn{s}^{-1}$, with a larger proportion lying between $10^{44}\, \rmn{erg} \, \rmn{s}^{-1}$ to around $3 \times 10^{45}\, \rmn{erg} \, \rmn{s}^{-1}$. The cavity power estimated using the buoyancy timescale has a mean of around $1.3 \times 10^{45}\, \rmn{erg} \, \rmn{s}^{-1}$, and thus overpredicts the average underlying jet power very slightly. We note, however, that cavity-estimated jet powers are unable to capture low and high jet powers in the same proportion as the underlying jet power. Cavity measurements summed at single epochs (coloured histogram) are also unable to capture extremes of the underlying jet power, with the majority of the distribution sitting between around $5 \times 10^{44}\, \rmn{erg} \, \rmn{s}^{-1}$ and $3 \times 10^{45}\, \rmn{erg} \, \rmn{s}^{-1}$. As discussed in the previous section, cavities are inflated over time periods during which the intrinsic jet power fluctuates, which causes averaging of the underlying fluctuations.

On the right, we show the intrinsic bolometric radio luminosity (top) and its cavity-estimated counterpart (bottom). The true radio luminosity distribution has an average of around $2 \times 10^{41}\, \rmn{erg} \, \rmn{s}^{-1}$, with most of the distribution sitting between around $3 \times 10^{40}\, \rmn{erg} \, \rmn{s}^{-1}$ and $1 \times 10^{42}\, \rmn{erg} \, \rmn{s}^{-1}$. On the other hand, cavity-estimated radio powers have a mean of around $1 \times 10^{41}\, \rmn{erg} \, \rmn{s}^{-1}$, with a range spreading from around $10^{39}\, \rmn{erg} \, \rmn{s}^{-1}$ to $4 \times 10^{41}\, \rmn{erg} \, \rmn{s}^{-1}$. Cavity-based radio measurements are unable to capture the upper end of the underlying radio luminosity distribution above $ 4 \times 10^{41}\, \rmn{erg} \, \rmn{s}^{-1}$. This is expected, as radio diagnostics extracted from cavities are not tied to the underlying radio morphology, but instead originate from cavity identification performed on X-ray emissivity maps, thus overlooking part of the global radio emission. Specifically, this can be explained by cavity identifications underpredicting the total radio power in the central 25~kpc where the radio power is expected to be highest\footnote{This is the case for FRI radio galaxies, which are core-brightened objects; our subgrid model for CR acceleration matches this physical picture by accelerating CR protons and electrons in an exponentially decreasing manner from the onset of a jet event.} (see Fig.~\ref{fig:cumulative_fraction_rad_prof}). Overall, however, the average cavity-estimated radio power only slightly underpredicts the average true radio power.

Due to cavity-measurements slightly over- and under-predicting the intrinsic jet and radio powers, respectively, we apply correction factors to the cavity-estimated jet and radio powers following
{
\begin{align}
f_{\rmn{corr,\,jet}} = \frac{P_{\rmn{cav}}}{P_{\rmn{jet}}} = 1.38
\quad \text{and} \quad
f_{\rmn{corr,\,radio}} = \frac{L_{\rmn{radio, \, cav}}}{L_{\rmn{radio}}} = 0.66, 
\label{eq:correction_factors}
\end{align}
}
in the rest of our analysis. We stress, however, that these correction factors affect only the intercept of linear regression fits, leaving the slope -- the primary focus of the analysis that follows -- unchanged. Generally, these factors are smaller than uncertainties in cavity timescale estimates, inaccurate cavity volumes due to projection effects or the assumption of a prolate ellipsoid geometry.

\section{The relation between jet power and radio luminosity: true versus cavity-estimated}\label{sec:results:relations-jet-radio-powers}

\subsection{The true relation}\label{subsec:true-relation}

\begin{figure}
	\centering
	\includegraphics[width=1.\columnwidth]{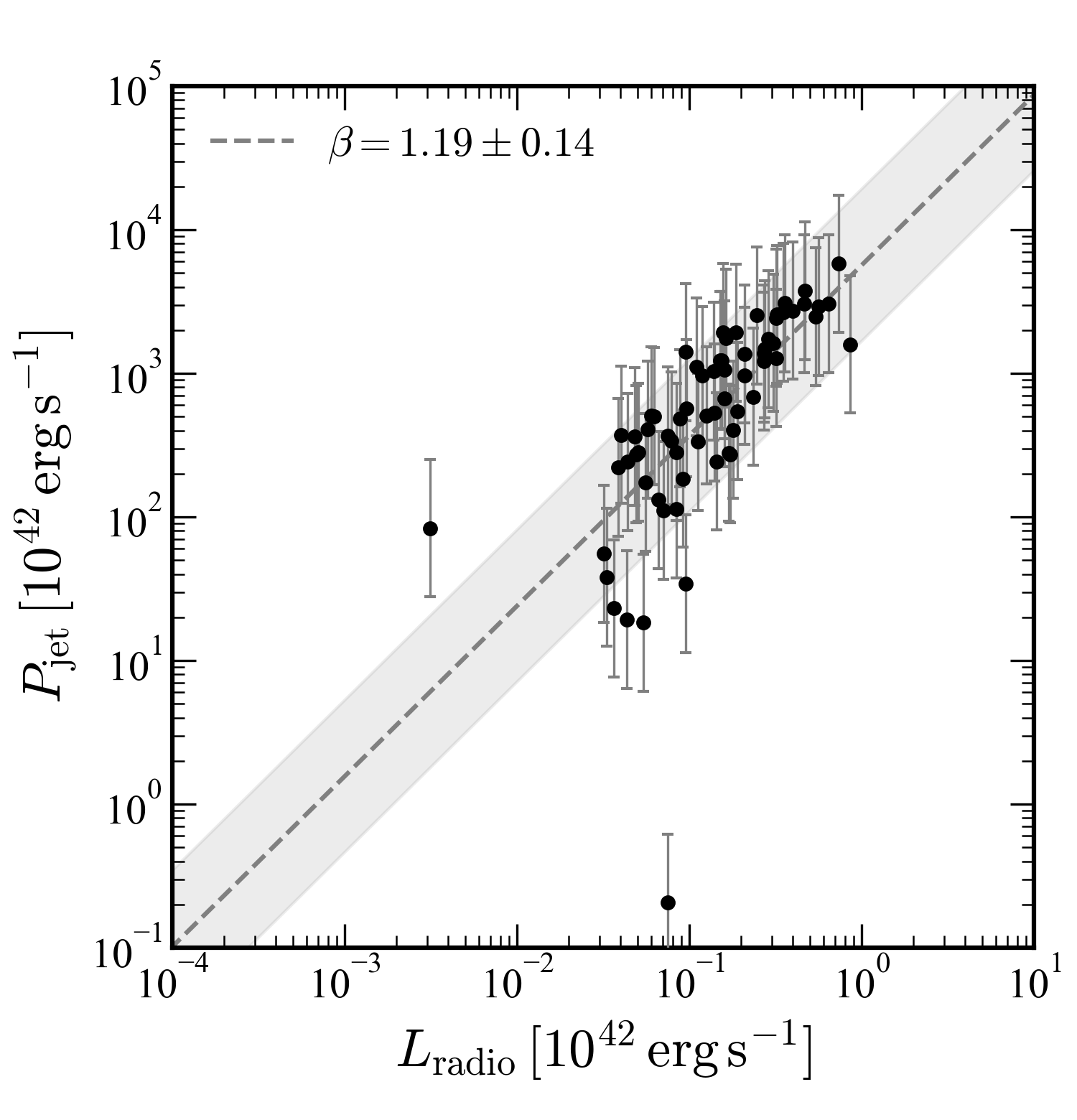}
	\caption{Relation between the true jet and radio powers over time for a single self-regulating cool-core system. The jet power is extracted directly from the simulation at intervals of ${\sim}15$~Myr, and the bolometric radio power is obtained by integrating the total radio synchrotron intensity in each image. Linear regression in double logarithmic space yields a slope of $\beta = 1.19 \pm 0.14$. The grey shaded region indicates the 1$\sigma$ scatter of the data about the best-fit relation. In a self-regulating cool-core cluster with an AGN in maintenance mode, the relationship between jet and radio power is slightly super-linear.}
	\label{fig:true_relation}
\end{figure}

The relationship between cavity power and radio luminosity has been extensively studied, in part to gauge whether the jet power could be inferred from the observed radio power in a given system. Before examining this relationship using our observationally-motivated cavity measurements, we first establish the relation between the intrinsic jet power and radio luminosities extracted directly from the simulation. In Fig.~\ref{fig:true_relation}, we present the true relation between jet power $P_{\rmn{jet}}$ and bolometric radio luminosity $L_{\rmn{radio}}$, where each point represents a single epoch -- both quantities are shown in Fig.~\ref{fig:time_evolution_true_vs_measured_quantities} in solid black and red lines, respectively.

We plot the jet power $P_{\rmn{jet}}$ and the bolometric radio luminosity $L_{\rmn{radio}}$ in units of $10^{42} \, \rmn{erg \, s}^{-1}$. Using the symmetric variability for the jet power (see Sect.~\ref{sec:methods:cavity-identification}) and performing a linear regression on the data in double logarithmic space yields a relation following
\begin{equation}
\log(P_{\rmn{jet}}) = (1.19 \pm 0.14) \log(L_{\rmn{radio}}) + (3.75 \pm 0.14),
\end{equation}
with a standard deviation (i.e. scatter) of 0.53 dex. Excluding jet powers below $10^{44}\, \rmn{erg} \, \rmn{s}^{-1}$ which correspond to abrupt drops in jet power not captured by the radio, and radio powers below $10^{40}\, \rmn{erg} \, \rmn{s}^{-1}$, would yield a similar slope of $\beta = 1.03 \pm 0.18$, and reduce the scatter to 0.25 dex.

This slightly super-linear slope is in contradiction with observational slope estimations using cavity measurements from real systems, which have found values between around 0.35 and 0.8, although these slopes arise from cavity measurements across multiple systems \citep{Birzan2004, Birzan2008, Cavagnolo2010, OSullivan2011, Godfrey2013, Godfrey2016, Kokotanekov2017}. We speculate that this quasi-linear correlation between jet and radio power is, in principle, expected to arise for an AGN where the jets directly accelerate CR electrons\footnote{We assume a conversion efficiency from jet to CR electron energy that is independent of jet power.} which produce the resulting radio emission. Indeed, an AGN in maintenance phase -- where jet activity is nearly continuous, albeit variable -- is able to regularly replenish CR electrons and maintain a linear correlation between jet and radio powers, counteracting the effect of cooling CR electrons following a single jet outburst. The start of such a process is visible around 1.65~Gyr when the jets nearly switch off, but the cooling time of some CR electrons is sufficiently long to keep the radio power at a floor value; this epoch is given by the data point at $(L_{\rmn{radio}}, P_{\rmn{jet}}) \approx (10^{-1}, 10^{-1}) \times 10^{42}\, \rmn{erg} \, \rmn{s}^{-1}$.

\subsection{The cavity-estimated relation}\label{subsec:cavity-relation}

\begin{figure}
	\centering
	\includegraphics[width=1.\columnwidth]{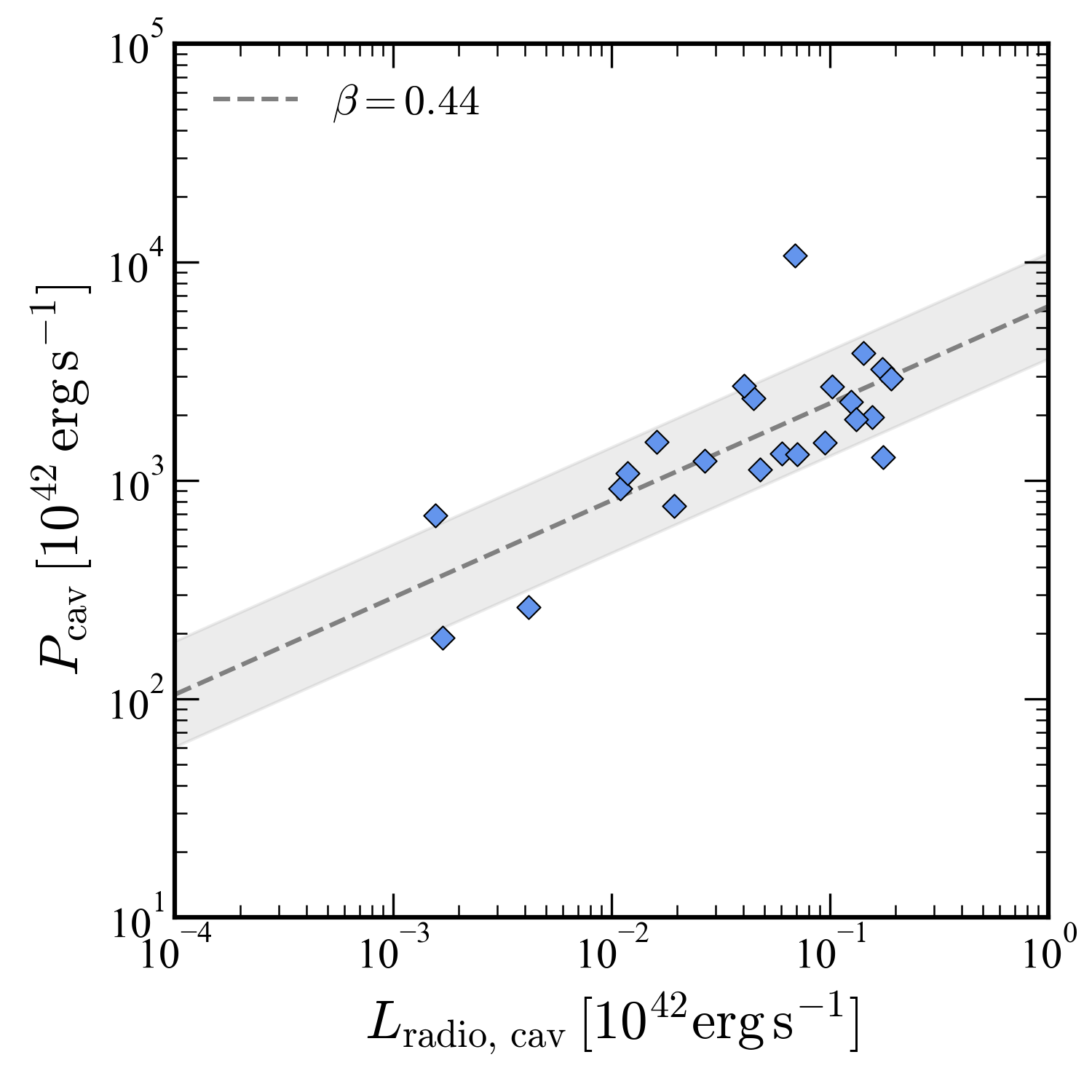}
	\caption{Relation between cavity-estimated jet and radio powers over time for a single self-regulating cool-core system. Each cavity power measurement $P_{\rmn{cav}}$ represents a single epoch in which the powers of individual cavities are summed. The cavity power is estimated using the buoyancy timescale. Each radio power measurement $L_{\rmn{radio,\, cav}}$ represents a single epoch in which the radio powers enclosed within the identified X-ray cavities are summed. The grey shaded region indicates the 1$\sigma$ scatter of the data about the best-fit relation. Linear regression in double logarithmic space yields a slope of $\beta = 0.44$, which is in line with slopes between 0.35 and 0.8 measured from cavity measurements of FRI jets in galaxy clusters.}
	\label{fig:measured_relation}
\end{figure}

\begin{figure}
	\centering
	\includegraphics[width=1.\columnwidth]{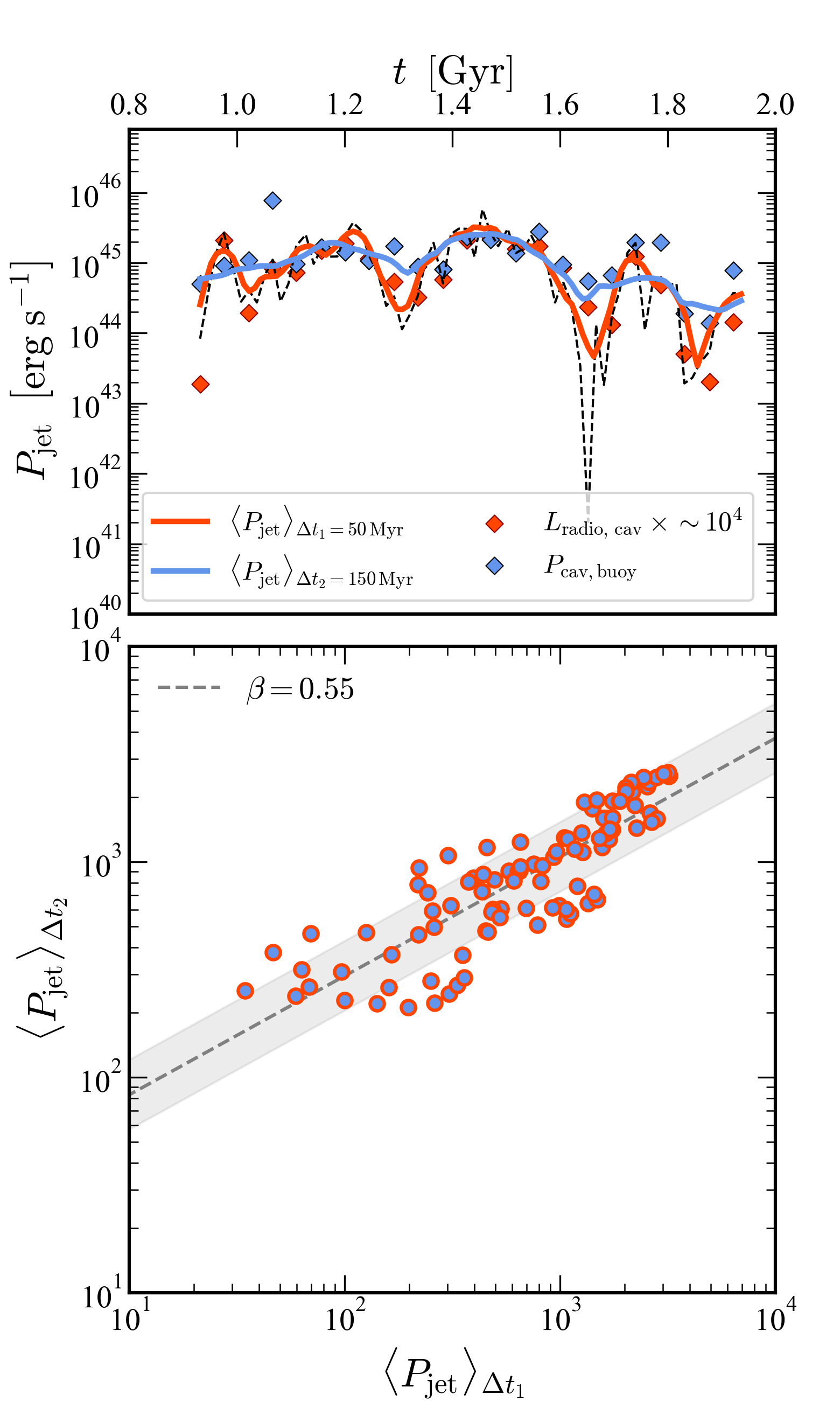}
	\caption{Minimal model illustrating how averaging a single intrinsic quantity over two different timescales produces a slope departing from unity. The intrinsic jet power which is shown by the black dashed line is smoothed with a uniform one-dimensional filter applied at two timescales, $\Delta t_1$ and $\Delta t_2$. Here $\Delta t_1 = 50$~Myr represents the approximate cooling time of CR electrons at 150~MHz in a $25~\mu$G magnetic field, and $\Delta t_2 = 150$~Myr represents the mean buoyancy time of our identified X-ray cavities. Cavity measurements of the jet and radio powers are shown with blue and red diamonds, respectively. Cavity radio powers have been re-normalised by a factor of $8\times10^3$ such that they overlap with the jet power. The grey shaded region indicates the 1$\sigma$ scatter of the data about the best-fit relation. The two averaging timescales applied to the intrinsic jet power qualitatively reproduce the behaviour of cavity-based jet and radio powers, and are responsible for the sub-linear slope estimated with cavity measurements.}
	\label{fig:toy_model}
\end{figure}

We now investigate the jet power--radio luminosity relation using our cavity measurements. Specifically, we make use of the cavity power estimated using the buoyancy crossing timescale, which reproduces the average underlying jet power most accurately (see Fig.~\ref{fig:histograms_all_timescales}). Additionally, we correct the cavity power and cavity-estimated radio power $L_{\rmn{radio, \, cav}}$ using Eq.~\eqref{eq:correction_factors}, which only affects the intercept estimate.

Performing a linear regression in double-logarithmic space using cavity measurements $P_{\rmn{cav}}$ and $L_{\rmn{radio,cav}}$ in units of $10^{42} \, \rmn{erg \, s}^{-1}$ yields the relation
\begin{equation}
\log(P_{\rmn{cav}}) = 0.44 \log(L_{\rmn{radio, cav}}) + 3.80
\end{equation}
with a scatter of 0.24 dex. This slope is consistent with the range of slopes $0.35 \leq \beta \leq 0.8$ obtained from observations of cavities in galaxy cluster systems \citep{Birzan2008, Kokotanekov2017}. The scatter is much smaller than that obtained in such studies, likely due to their data originating from different systems while ours originates from a single galaxy cluster. Moreover, this scatter of 0.24 dex is also smaller than that of the intrinsic jet -- radio power relation of 0.53 dex. The reason for this lies in cavity-based jet and radio powers not capturing the extremes of the underlying distributions (discussed in Sect.~\ref{subsec:results:statistical-behaviour-jet-radio-lum}) and therefore only spanning two orders of magnitude, while the underlying jet and radio powers span more.

Observations of thermal bremsstrahlung X-ray emission tend to be biased towards dense gas in the centre of cool-core clusters, making X-ray cavities more easily detectable closer to the cluster centre. Similarly, radio observations of AGN-inflated lobes are biased towards young, more recently accelerated CR electron plasma, which preferentially lies closer to the central engine in FRI radio galaxies predominant in these X-ray cavity systems. Generally, the cavity X-ray contrast and bubble radio luminosity thus decrease roughly linearly (or more steeply) with increasing distance from the cluster centre, with the angle between the bubble trajectory and the plane of the sky also affecting the detectability \citep{Ensslin2002}. This bias likely explains why X-ray cavities detected in observational samples are predominantly located at $R \leq 90$~kpc, with fewer cavities found at $ 90 \,\rmn{kpc} \leq R \leq 180 \,\rmn{kpc}$ \citep[see Table 5 in][]{Rafferty2006}. We checked the effect of this bias on our sample in Fig.~\ref{fig:measured_relation_radial_cuts} by applying sequential radial cuts to the cavity measurements included to estimate the slope, and find that the slope varies from $0.44 \leq \beta \leq 0.46$: our cavity-estimated slope does not appear biased by our cavity detections at larger radii.

Overall, although cavity measurements accurately reproduce the underlying jet and radio powers in an average sense (see Fig.~\ref{fig:histograms_true_vs_measured_quantities}), the obtained relation departs from the slightly super-linear correlation obtained using the true quantities (Fig.~\ref{fig:true_relation}). We investigate the reason for this in the next section.

\begin{table}
	\centering
	\caption{Results for our linear regression in double logarithmic space for the different relations presented in this work. All luminosities and powers are measured in units of $10^{42} \, \rmn{erg \, s}^{-1}$.}
	\label{tab:results_different_relations}
	\begin{tabular}{llllcc}
		\hline\hline
		Relation & Figure & Slope & Intercept & Scatter \\
		&     & &           & (dex)   \\
		\hline
		$P_{\rm{jet}}$--$L_{\rm{radio}}$ &Fig.~\ref{fig:true_relation} & $1.19^{+0.14}_{-0.14}$ & $3.75^{+0.14}_{-0.14}$ & 0.53  \\
		$P_{\rm{cav}}$--$L_{\rm{radio, \, cav}}$ &Fig.~\ref{fig:measured_relation} & 0.44 & 3.80 & 0.24  \\
		$L_{\rm{radio, \, cav}}$--$L_{\rm{radio}}$ &Fig.~\ref{fig:relation_Lrad_vs_Lrad_cav} & 1.16 & -0.33 & 0.23 \\
		$P_{\rm{cav}}$--$P_{\rm{jet}}$ &Fig.~\ref{fig:relation_Pcav_vs_Pjet} & 0.24 & 2.54 & 0.29  \\
		\hline
	\end{tabular}
\end{table}

\section{A simple model for the jet power--radio luminosity relation}\label{sec:results:averaging-timescales-drives-relation}

In Sect.~\ref{subsec:results:time-evol-jet-radio-lum}, we noted that cavity-estimated jet and radio powers exhibit different qualitative behaviour. Cavity jet powers display significantly damped fluctuations relative to the intrinsic jet power they are intended to trace, whereas cavity-estimated radio powers reproduce the oscillations of the underlying radio power far more faithfully. This contrast can be understood as cavity jet powers being smoothed over longer timescales than cavity-estimated radio powers. To investigate the consequences of this, we construct a minimal illustrative model, shown in Fig.~\ref{fig:toy_model}. The top panel displays the intrinsic jet power (dashed black line), to which a one-dimensional smoothing filter of the form
\begin{equation}
    \langle f\rangle_{\Delta t} (t)= \frac{1}{\Delta t} \int\limits^{t+\Delta t/2}_{t-\Delta t/2} f(t') \, \rm{d}t'
\end{equation}
is applied. We use two distinct timescales, $\Delta t_1$ and $\Delta t_2$, yielding two smoothed jet power evolutions shown in red and blue, respectively.

The first smoothed jet power obtained with $\Delta t_1 = 50$~Myr tracks the fluctuations of the true jet power on short timescales and exhibits large amplitude oscillations. This smoothing timescale can be estimated as follows: at 150~MHz in a 25~$\mu$G magnetic field\footnote{Our self-consistently evolved magnetic fields range from 1 to 50~$\mu$G \citepalias[see][for more details]{Jlassi2026b}.}, the cooling timescale of CR electrons at this momentum is around 50~Myr. Due to averaging on a short timescale, $\langle P_{\rmn{jet}}\rangle_{\Delta t_1}$ remains above a floor value even when the intrinsic jet power decreases by several orders of magnitude, as seen around 1.65~Gyr. This behaviour is precisely that exhibited by the bolometric radio luminosity in Fig.~\ref{fig:time_evolution_true_vs_measured_quantities}, which responds to changes in jet power on similarly short timescales. Choosing $\Delta t_1$ according to this single cooling timescale estimate captures the qualitative evolution of the cavity-estimated radio power relative to the jet power, as indicated by the comparable behaviour of the red curve and diamonds. We emphasise, however, that this single timescale is only a simplified proxy for the averaging behaviour of the radio emission: our actual modelling involves a full spectrum of CR electron populations, each evolved spatially and temporally according to local acceleration and cooling processes, and is therefore considerably more complex than what a single cooling timescale can capture.

The second smoothed jet power, obtained with a larger smoothing timescale of $\Delta t_2 = 150$~Myr, on the other hand, exhibits much less variability than the intrinsic jet power. This value is the average buoyancy timescale across all individual cavity measurements. The behaviour of $\langle P_{\rmn{jet}}\rangle_{\Delta t_2}$ mimics the evolution of cavity-estimated jet powers, shown with blue diamonds. The larger averaging timescale causes $\langle P_{\rmn{jet}}\rangle_{\Delta t_2}$ to fluctuate far less than the intrinsic jet power, introducing significant discrepancies between the two -- most notably around 1.3~Gyr, where the intrinsic jet power decreases by more than an order of magnitude while $\langle P_{\rmn{jet}}\rangle_{\Delta t_2}$ decreases only marginally.

The bottom panel shows the relation between the two time-averaged jet powers, $\langle P_{\rmn{jet}}\rangle_{\Delta t_1}$ and $\langle P_{\rmn{jet}}\rangle_{\Delta t_2}$,  illustrating the consequence of applying different smoothing timescales to the same intrinsic quantity. Linear regression yields a logarithmic slope of $\beta = 0.55$, despite both quantities being derived from the same underlying jet power. This minimal model therefore demonstrates that correlating two quantities that trace the same underlying physical process, but are smoothed over different timescales, naturally produces a slope departing from unity. This offers an explanation for the cavity-estimated jet power--radio luminosity relation producing a logarithmic slope of $\beta = 0.44$ (Fig.~\ref{fig:measured_relation}), whereas the intrinsic jet power--radio luminosity relation has a slightly super-linear logarithmic slope (Fig.~\ref{fig:true_relation}).

Specifically, cavity-estimated jet powers inherently average the underlying jet power over timescales longer than the shortest CR electron cooling timescale affecting the bolometric radio luminosity, making them poor tracers of the instantaneous jet power. To confirm this, we examine how cavity-estimated quantities correlate with their intrinsic counterparts and show these relations in Appendix~\ref{appendix:relations-cavity-true}.
The cavity-estimated bolometric radio luminosity $L_{\rmn{radio, \, cav}}$ traces the intrinsic radio luminosity $L_{\rmn{radio}}$ closely (Fig.~\ref{fig:relation_Lrad_vs_Lrad_cav}), with $\beta = 1.16$, and a scatter of 0.23~dex; see Table~\ref{tab:results_different_relations} for a summary of all linear regression results. This slightly super-linear logarithmic slope is similar to that obtained with the true jet and radio powers (Fig.~\ref{fig:true_relation}), and validates that cavity-estimated radio power measurements are reliable tracers of the underlying radio power.

In contrast, linear regression of the logarithm of the cavity-estimated jet power $P_{\rmn{cav}}$ against the logarithm of the intrinsic jet power $P_{\rmn{jet}}$ (Fig.~\ref{fig:relation_Pcav_vs_Pjet}) yields $\beta = 0.24$, with a scatter of 0.29~dex. This slope largely departing from unity confirms that cavity-estimated jet powers do not reliably trace the underlying jet power on short timescales. Taken together, these relations indicate that the large averaging timescales inherent to cavity-estimated jet powers are responsible for biasing the logarithmic slope of the $P_{\rmn{cav}}$ -- $L_{\rmn{radio, \,cav}}$ relation (Fig.~\ref{fig:measured_relation}) away from unity.

Theoretical models have derived estimates for the slope between radio and cavity power by assuming the lobe pressure to be given by the minimum-energy magnetic field strength and the lobe spectral index \citep[see][for a thorough derivation of this model and its implications]{Godfrey2016}. According to this model, the slope dictating the relation between $P_{\rmn{jet}}$ and $L_{\rmn{radio}}$ ultimately depends on the spectral index of the considered radio region. We note in our own model that the range of radial positions of the identified cavities implies a range of spectral indices for the corresponding radio bubbles\footnote{Local spectral information as well as spectral index maps are shown in figures~6 and B.2 in \citetalias{Jlassi2026b}.}, due to CR electrons filling the cavities progressively cooling as cavities rise in the cluster atmosphere. Moreover, uncertainties in radio lobe dynamics as well as the range of systems included in observational studies of this relation, further complicate the prediction of this scaling relation. Our model provides an alternative explanation for the sub-linear scaling between cavity and radio powers, which only relies on time-averaging arguments. Specifically, the averaging of the jet power -- which is responsible for both cavity and radio powers -- across two differing timescales naturally leads to a largely sub-linear slope, in contrast to the slightly super-linear slope obtained from the intrinsic quantities.

\section{Limitations}

We now discuss the applicability of the results presented in this work to the relation measured across systems. The near-linear slope we recover from intrinsic jet and radio powers in Sect.~\ref{subsec:true-relation} is specific to an AGN in maintenance phase, and may not generalise to systems undergoing extended interruptions or drastic changes in jet activity. For AGNs in such an intermittent mode, each data point in the jet power--radio luminosity relation would reflect a different evolutionary stage, in turn biasing the slope away from unity even before cavity measurement effects are considered. Averaging effects (discussed in Sect.~\ref{sec:results:averaging-timescales-drives-relation}) could still be used to explain the slope, albeit on much larger timescales due to the AGN's intermittent nature. However, this caveat is of limited impact for cool-core clusters specifically: nearly all central radio galaxies in these systems display ongoing radio-AGN activity \citep{Sabater2019}, indicating that AGNs in cool-core clusters likely operate in a continuous, maintenance mode, rather than an intermittent one. Our result, obtained for a maintenance mode AGN, is therefore most applicable to the cool-core population.

While the averaging timescale for cavity powers in Sect.~\ref{sec:results:averaging-timescales-drives-relation} was set using the mean cavity buoyancy timescale, in principle readily obtained from cavity measurements, the averaging timescale for radio powers was estimated using cooling timescales of CR electrons, which are set by the magnetic field strength. This chosen timescale is illustrative of the temporal behaviour of the radio luminosity, yet it remains unclear whether a singular characteristic cooling timescale could be applied across multiple cool-core cluster systems. Magnetic field strength measurements in AGN lobes rely on equipartition arguments and vary across cavity systems, ranging between a few $\mu$G to tens of $\mu$G \citep{Birzan2008}, making the choice of a single averaging timescale to describe the radio power data across systems difficult. For these reasons, although our model relies on simple averaging arguments which should be applicable in single systems hosting maintenance-mode AGNs, constraining the jet power--radio luminosity scaling relation of cavity measurements across many systems remains a challenge. We defer the application of this model to multiple systems to future work.

\section{Conclusions}\label{sec:conclusions}

In galaxy clusters, the relation between jet power and radio luminosity has been constrained using measurements of AGN jet-inflated X-ray cavities together with their associated radio emission \citep[e.g.][]{Birzan2008}. We investigate this relation using simulations. We have analysed the self-regulated AGN jet simulation of an isolated Perseus-like cool-core cluster with spatially and temporally evolved radio-emitting CR electron spectra using a Fokker--Planck solver from \citetalias{Jlassi2026b}. We identified X-ray cavities inflated by the AGN jets and extract radio properties in these regions. Our study focused on answering three questions:

\begin{enumerate}
	\item \textbf{How well do cavity measurements capture the underlying jet and radio powers?} Quantitatively, cavity powers $P_{\rmn{cav}}$ and cavity-estimated bolometric radio luminosities $L_{\rmn{radio,\, cav}}$ recover the underlying average jet and radio powers but are unable to capture the extremes of the underlying power distributions (Fig.~\ref{fig:histograms_true_vs_measured_quantities}). Qualitatively, the temporal evolution of jet and radio powers reveals that cavity powers exhibit significantly less variability than the underlying jet power, owing to cavities being inflated over timescales larger than the jet variability timescale -- with the latter being limited to 15~Myr by the simulation output frequency. Cavity-estimated radio powers accurately trace variations of the underlying radio power (Fig.~\ref{fig:time_evolution_true_vs_measured_quantities}), due to short enough CR electron cooling times.

	\item \textbf{What is the intrinsic jet power--radio luminosity relation in a self-regulated cool-core cluster, and how does it compare with its cavity-estimated counterpart?} For a single self-regulating cool-core system investigated over time, we obtain a slightly super-linear relation described by a slope of $\beta = 1.19 \pm 0.14$ using the true jet and radio powers (Fig.~\ref{fig:true_relation}). Using cavity-estimated jet and radio powers from the same simulation, we instead obtain a slope of $\beta = 0.44$ (Fig.~\ref{fig:measured_relation}), which is comparable to results between 0.35 and 0.8 obtained in galaxy cluster systems hosting FRI radio sources \citep{Birzan2008, Kokotanekov2017}.

	\item \textbf{Where does the cavity-estimated sub-linear correlation between radio and jet powers originate from?} We construct a minimal illustrative model, which demonstrates that smoothing the underlying jet power over two distinct timescales $\Delta t_1$ and $\Delta t_2$ naturally produces a slope departing from unity between these two differently-averaged quantities (Fig.~\ref{fig:toy_model}). The shorter averaging timescale of around $\Delta t_1= 50$~Myr mimics the cavity-estimated radio power, which traces the underlying jet power accurately but remains above a floor value due to longer CR electron loss timescales in comparison to the jet variability timescale. The longer averaging timescale of around $\Delta t_2=150$~Myr instead represents cavity-estimated jet powers, which fluctuate only marginally in comparison to the underlying jet power. The largely sub-linear correlation obtained using cavity-based measurements therefore reflects a difference in averaging timescale between cavity-estimated jet and radio powers.
\end{enumerate}
Whether this model can be used to calibrate the relation across many systems remains an open question which will be tackled in future work. In principle, this model suggests a potential avenue to calibrate the jet power--radio luminosity relation, provided the magnetic field strengths, which set the cooling times, are sufficiently well known.

\begin{acknowledgements}
	The authors thank David Rafferty, Laura B\^irzan and Marcus Brüggen for helpful conversations at the inception of this work. The analysis of the simulations presented in this work were performed using the Python package \textsc{Paicos} \citep{Berlok2024}. LJ and CP  acknowledge support from the Deutsche Forschungsgemeinschaft (DFG, German Research Foundation) as part of the DFG Research Unit FOR5195 – project number 443220636. RW acknowledges funding of a Leibniz Junior Research Group (project number J131/2022). CP and JW acknowledge support from the European Research Council via the ERC Advanced Grant ``PICOGAL'' (project ID 101019746). PG acknowledges financial support from the European Research Council via the ERC Synergy Grant ``ECOGAL'' (project ID 855130).
\end{acknowledgements}

\section*{Data Availability}

The data underlying this article will be shared on reasonable request to the corresponding author.

\bibliographystyle{aa}
\bibliography{paper.bib}

@ARTICLE{Ensslin2002,
       author = {{En{\ss}lin}, T.~A. and {Heinz}, S.},
        title = "{Radio and X-ray detectability of buoyant radio plasma bubbles in clusters of galaxies}",
      journal = {\aap},
         year = 2002,
        month = mar,
       volume = {384},
        pages = {L27-L30},
          doi = {10.1051/0004-6361:20020207},
archivePrefix = {arXiv},
       eprint = {astro-ph/0202101},
 primaryClass = {astro-ph},
       adsurl = {https://ui.adsabs.harvard.edu/abs/2002A&A...384L..27E}
}

@ARTICLE{Kaiser1997,
       author = {{Kaiser}, Christian R. and {Alexander}, Paul},
        title = "{A self-similar model for extragalactic radio sources}",
      journal = {\mnras},
         year = 1997,
        month = mar,
       volume = {286},
       number = {1},
        pages = {215-222},
          doi = {10.1093/mnras/286.1.215},
       adsurl = {https://ui.adsabs.harvard.edu/abs/1997MNRAS.286..215K}
}

@article{Aharonian2010,
  title = {Angular, Spectral, and Time Distributions of Highest Energy Protons and Associated Secondary Gamma-Rays and Neutrinos Propagating through Extragalactic Magnetic and Radiation Fields},
  author = {Aharonian, F. A. and Kelner, S. R. and Prosekin, A. Y.},
  year = 2010,
  month = aug,
  journal = {Physical Review D},
  volume = {82},
  number = {4},
  eprint = {1006.1045},
  primaryclass = {astro-ph},
  pages = {043002},
  issn = {1550-7998, 1550-2368},
  doi = {10.1103/PhysRevD.82.043002},
  urldate = {2025-03-10},
  archiveprefix = {arXiv},
  langid = {english}
}

@article{Berlok2024,
  title = {Paicos: A Python Package for Analysis of (Cosmological)Simulations Performed with Arepo},
  shorttitle = {Paicos},
  author = {Berlok, Thomas and Jlassi, L{\'e}na and Puchwein, Ewald and Haugb{\o}lle, Troels},
  year = 2024,
  month = apr,
  journal = {Journal of Open Source Software},
  volume = {9},
  number = {96},
  pages = {6296},
  issn = {2475-9066},
  doi = {10.21105/joss.06296},
  urldate = {2024-04-22},
  copyright = {http://creativecommons.org/licenses/by/4.0/},
  langid = {english}
}

@article{Birzan2004,
  title = {A Systematic Study of Radio-Induced x-Ray Cavities in Clusters, Groups, and Galaxies},
  author = {Birzan, L. and Rafferty, D. A. and McNamara, B. R. and Wise, M. W. and Nulsen, P. E. J.},
  year = 2004,
  month = jun,
  journal = {The Astrophysical Journal},
  volume = {607},
  number = {2},
  eprint = {astro-ph/0402348},
  pages = {800--809},
  issn = {0004-637X, 1538-4357},
  doi = {10.1086/383519},
  urldate = {2023-04-11},
  archiveprefix = {arXiv},
  langid = {english}
}

@article{Birzan2008,
  title = {Radiative Efficiency and Content of Extragalactic Radio Sources: {{Toward}} a Universal Scaling Relation between Jet Power and Radio Power},
  shorttitle = {Radiative Efficiency and Content of Extragalactic Radio Sources},
  author = {B{\^i}rzan, L. and McNamara, B. R. and Nulsen, P. E. J. and Carilli, C. L. and Wise, M. W.},
  year = 2008,
  month = oct,
  journal = {The Astrophysical Journal},
  volume = {686},
  number = {2},
  pages = {859--880},
  issn = {0004-637X, 1538-4357},
  doi = {10.1086/591416},
  urldate = {2025-06-18},
  langid = {english}
}

@article{Boehringer1993,
  title = {A {{ROSAT HRI}} Study of the Interaction of the X-Ray Emitting Gas and Radio Lobes of {{NGC}} 1275.},
  author = {Boehringer, H. and Voges, W. and Fabian, A. C. and Edge, A. C. and Neumann, D. M.},
  year = 1993,
  month = oct,
  journal = {Monthly Notices of the Royal Astronomical Society},
  volume = {264},
  pages = {L25-L28},
  publisher = {OUP},
  issn = {0035-8711},
  doi = {10.1093/mnras/264.1.L25},
  urldate = {2025-04-07}
}

@article{Bourne2019,
  title = {{{AGN}} Jet Feedback on a Moving Mesh: Lobe Energetics and x-Ray Properties in a Realistic Cluster Environment},
  shorttitle = {{{AGN}} Jet Feedback on a Moving Mesh},
  author = {Bourne, Martin A. and Sijacki, Debora and Puchwein, Ewald},
  year = 2019,
  month = nov,
  journal = {Monthly Notices of the Royal Astronomical Society},
  volume = {490},
  number = {1},
  eprint = {1901.11030},
  primaryclass = {astro-ph},
  pages = {343--349},
  issn = {0035-8711, 1365-2966},
  doi = {10.1093/mnras/stz2604},
  urldate = {2023-04-11},
  archiveprefix = {arXiv},
  langid = {english}
}

@article{Branduardi-Raymont1981,
  title = {Soft {{X-ray}} Images of the Central Region of the {{Perseus}} Cluster},
  author = {{Branduardi-Raymont}, G. and Fabricant, D. and Feigelson, E. and Gorenstein, P. and Grindlay, J. and Soltan, A. and Zamorani, G.},
  year = 1981,
  month = aug,
  journal = {The Astrophysical Journal},
  volume = {248},
  pages = {55},
  issn = {0004-637X, 1538-4357},
  doi = {10.1086/159129},
  urldate = {2026-05-31},
  langid = {english}
}

@article{Cavagnolo2009,
  title = {Intracluster Medium Entropy Profiles for a Chandra Archival Sample of Galaxy Clusters},
  author = {Cavagnolo, Kenneth W. and Donahue, Megan and Voit, G. Mark and Sun, Ming},
  year = 2009,
  month = may,
  journal = {The Astrophysical Journal Supplement Series},
  volume = {182},
  number = {1},
  eprint = {0902.1802},
  primaryclass = {astro-ph},
  pages = {12--32},
  issn = {0067-0049, 1538-4365},
  doi = {10.1088/0067-0049/182/1/12},
  urldate = {2023-04-11},
  archiveprefix = {arXiv},
  langid = {english}
}

@article{Cavagnolo2010,
  title = {A Relationship between Agn Jet Power and Radio Power},
  author = {Cavagnolo, K. W. and McNamara, B. R. and Nulsen, P. E. J. and Carilli, C. L. and Jones, C. and B{\^i}rzan, L.},
  year = 2010,
  month = sep,
  journal = {The Astrophysical Journal},
  volume = {720},
  number = {2},
  pages = {1066--1072},
  issn = {0004-637X, 1538-4357},
  doi = {10.1088/0004-637X/720/2/1066},
  urldate = {2023-10-26},
  langid = {english}
}

@article{Churazov2000,
  title = {Asymmetric, Arc Minute Scale Structures around {{NGC}} 1275},
  author = {Churazov, E and Forman, W and Jones, C and Bohringer, H},
  year = 2000,
  langid = {english}
}

@article{Churazov2001,
  title = {Evolution of {{Buoyant Bubbles}} in {{M87}}},
  author = {Churazov, E. and Br{\"u}ggen, M. and Kaiser, C. R. and B{\"o}hringer, H. and Forman, W.},
  year = 2001,
  month = jun,
  journal = {The Astrophysical Journal},
  volume = {554},
  pages = {261--273},
  publisher = {IOP},
  issn = {0004-637X},
  doi = {10.1086/321357},
  urldate = {2026-05-19}
}

@article{Churazov2003,
  title = {{{XMM-newton}} Observations of the Perseus Cluster {{I}}: {{The}} Temperature and Surface Brightness Structure},
  shorttitle = {{{XMM-newton}} Observations of the Perseus Cluster {{I}}},
  author = {Churazov, E. and Forman, W. and Jones, C. and B{\"o}hringer, H.},
  year = 2003,
  month = jun,
  journal = {The Astrophysical Journal},
  volume = {590},
  number = {1},
  eprint = {astro-ph/0301482},
  pages = {225--237},
  issn = {0004-637X, 1538-4357},
  doi = {10.1086/374923},
  urldate = {2023-04-11},
  archiveprefix = {arXiv},
  langid = {english}
}

@article{Crawford1999,
  title = {The {{ROSAT Brightest Cluster Sample}} -- {{III}}. {{Optical}} Spectra of the Central Cluster Galaxies},
  author = {Crawford, C. S. and Allen, S. W. and Ebeling, H. and Edge, A. C. and Fabian, A. C.},
  year = 1999,
  month = jul,
  journal = {Monthly Notices of the Royal Astronomical Society},
  volume = {306},
  number = {4},
  pages = {857--896},
  issn = {0035-8711, 1365-2966},
  doi = {10.1046/j.1365-8711.1999.02583.x},
  urldate = {2026-04-14},
  langid = {english}
}

@article{Croston2018,
  title = {Particle Content, Radio-Galaxy Morphology, and Jet Power: All Radio-Loud {{AGN}} Are Not Equal},
  shorttitle = {Particle Content, Radio-Galaxy Morphology, and Jet Power},
  author = {Croston, J H and Ineson, J and Hardcastle, M J},
  year = 2018,
  month = may,
  journal = {Monthly Notices of the Royal Astronomical Society},
  volume = {476},
  number = {2},
  pages = {1614--1623},
  issn = {0035-8711, 1365-2966},
  doi = {10.1093/mnras/sty274},
  urldate = {2025-02-25},
  langid = {english}
}

@article{Daly2012,
  title = {The Relationship between Beam Power and Radio Power for Classical Double Radio Sources: {{{\emph{Beam}}}}{\emph{ Power and Radio Power}}},
  shorttitle = {The Relationship between Beam Power and Radio Power for Classical Double Radio Sources},
  author = {Daly, {\relax Ruth}. A. and Sprinkle, Trevor B. and O'Dea, Christopher P. and Kharb, Preeti and Baum, Stefi A.},
  year = 2012,
  month = jul,
  journal = {Monthly Notices of the Royal Astronomical Society},
  volume = {423},
  number = {3},
  pages = {2498--2502},
  issn = {00358711},
  doi = {10.1111/j.1365-2966.2012.21060.x},
  urldate = {2026-01-29},
  langid = {english}
}

@article{Dubois2010,
  title = {Jet-Regulated Cooling Catastrophe: {{Jet-regulated}} Cooling Catastrophe},
  shorttitle = {Jet-Regulated Cooling Catastrophe},
  author = {Dubois, Yohan and Devriendt, Julien and Slyz, Adrianne and Teyssier, Romain},
  year = 2010,
  month = dec,
  journal = {Monthly Notices of the Royal Astronomical Society},
  volume = {409},
  number = {3},
  pages = {985--1001},
  issn = {00358711},
  doi = {10.1111/j.1365-2966.2010.17338.x},
  urldate = {2023-04-11},
  langid = {english}
}

@article{Dunn2004,
  title = {Particle Energies and Filling Fractions of Radio Bubbles in Cluster Cores},
  author = {Dunn, R. J. H. and Fabian, A. C.},
  year = 2004,
  month = dec,
  journal = {Monthly Notices of the Royal Astronomical Society},
  volume = {355},
  number = {3},
  pages = {862--873},
  issn = {1365-2966, 0035-8711},
  doi = {10.1111/j.1365-2966.2004.08365.x},
  urldate = {2025-07-04},
  langid = {english}
}

@article{Dunn2006,
  title = {Investigating {{AGN}} Heating in a Sample of Nearby Clusters},
  author = {Dunn, R. J. H. and Fabian, A. C.},
  year = 2006,
  month = dec,
  journal = {Monthly Notices of the Royal Astronomical Society},
  volume = {373},
  number = {3},
  pages = {959--971},
  issn = {0035-8711},
  doi = {10.1111/j.1365-2966.2006.11080.x},
  urldate = {2026-06-16}
}

@article{Ehlert2018,
  title = {Simulations of the Dynamics of Magnetized Jets and Cosmic Rays in Galaxy Clusters},
  author = {Ehlert, K and Weinberger, R and Pfrommer, C and Pakmor, R and Springel, V},
  year = 2018,
  month = dec,
  journal = {Monthly Notices of the Royal Astronomical Society},
  volume = {481},
  number = {3},
  pages = {2878--2900},
  issn = {0035-8711, 1365-2966},
  doi = {10.1093/mnras/sty2397},
  urldate = {2023-04-11},
  langid = {english}
}

@article{Ehlert2021,
  title = {Connecting Turbulent Velocities and Magnetic Fields in Galaxy Cluster Simulations with Active Galactic Nuclei Jets},
  author = {Ehlert, K and Weinberger, R and Pfrommer, C and Springel, V},
  year = 2021,
  month = mar,
  journal = {Monthly Notices of the Royal Astronomical Society},
  volume = {503},
  number = {1},
  pages = {1327--1344},
  issn = {0035-8711, 1365-2966},
  doi = {10.1093/mnras/stab551},
  urldate = {2023-04-11},
  langid = {english}
}

@article{Ehlert2023,
  title = {Self-Regulated {{AGN}} Feedback of Light Jets in Cool-Core Galaxy Clusters},
  author = {Ehlert, K and Weinberger, R and Pfrommer, C and Pakmor, R and Springel, V},
  year = 2023,
  month = jan,
  journal = {Monthly Notices of the Royal Astronomical Society},
  volume = {518},
  number = {3},
  pages = {4622--4645},
  issn = {0035-8711},
  doi = {10.1093/mnras/stac2860},
  urldate = {2025-06-19}
}

@article{Fabian1981,
  title = {The Distribution and Morphology of X-Ray-Emitting Gas in the Core of the Perseus Cluster},
  author = {Fabian, A. C. and Hu, E. M. and Cowie, L. L. and Grindlay, J.},
  year = 1981,
  month = aug,
  journal = {The Astrophysical Journal},
  volume = {248},
  pages = {47},
  issn = {0004-637X, 1538-4357},
  doi = {10.1086/159128},
  urldate = {2023-04-11},
  langid = {english}
}

@article{Fabian1994,
  title = {Cooling Flows in Clusters of Galaxies},
  author = {Fabian, A. C.},
  year = 1994,
  month = jan,
  journal = {Annual Review of Astronomy and Astrophysics},
  volume = {32},
  pages = {277--318},
  issn = {0066-4146},
  doi = {10.1146/annurev.aa.32.090194.001425},
  urldate = {2025-04-08}
}

@article{Fabian2012,
  title = {Observational Evidence of {{AGN}} Feedback},
  author = {Fabian, A. C.},
  year = 2012,
  month = sep,
  journal = {Annual Review of Astronomy and Astrophysics},
  volume = {50},
  number = {1},
  eprint = {1204.4114},
  primaryclass = {astro-ph},
  pages = {455--489},
  issn = {0066-4146, 1545-4282},
  doi = {10.1146/annurev-astro-081811-125521},
  urldate = {2023-04-11},
  archiveprefix = {arXiv},
  langid = {english}
}

@article{Fanaroff1974,
  title = {The Morphology of Extragalactic Radio Sources of High and Low Luminosity},
  author = {Fanaroff, B. L. and Riley, J. M.},
  year = 1974,
  month = may,
  journal = {Monthly Notices of the Royal Astronomical Society},
  volume = {167},
  pages = {31P-36P},
  issn = {0035-8711},
  doi = {10.1093/mnras/167.1.31P},
  urldate = {2023-04-11}
}

@article{Godfrey2013,
  title = {{{AGN JET KINETIC POWER AND THE ENERGY BUDGET OF RADIO GALAXY LOBES}}},
  author = {Godfrey, L. E. H. and Shabala, S. S.},
  year = 2013,
  month = mar,
  journal = {The Astrophysical Journal},
  volume = {767},
  number = {1},
  pages = {12},
  issn = {0004-637X, 1538-4357},
  doi = {10.1088/0004-637X/767/1/12},
  urldate = {2025-10-14},
  copyright = {http://iopscience.iop.org/info/page/text-and-data-mining},
  langid = {english}
}

@article{Godfrey2016,
  title = {Mutual Distance Dependence Drives the Observed Jet-Power--Radio-Luminosity Scaling Relations in Radio Galaxies},
  author = {Godfrey, L. E. H. and Shabala, S. S.},
  year = 2016,
  month = feb,
  journal = {Monthly Notices of the Royal Astronomical Society},
  volume = {456},
  number = {2},
  pages = {1172--1184},
  issn = {0035-8711, 1365-2966},
  doi = {10.1093/mnras/stv2712},
  urldate = {2025-10-02},
  langid = {english}
}

@article{Gull1973,
  title = {Bubble {{Model}} of {{Extragalactic Radio Sources}}},
  author = {Gull, S. F. and Northover, K. J. E.},
  year = 1973,
  month = jul,
  journal = {Nature},
  volume = {244},
  number = {5411},
  pages = {80--83},
  publisher = {Nature Publishing Group},
  issn = {1476-4687},
  doi = {10.1038/244080a0},
  urldate = {2026-05-31},
  copyright = {1973 Springer Nature Limited},
  langid = {english}
}

@article{Guo2011,
  title = {Cosmic-Ray-Dominated Agn Jets and the Formation of x-Ray Cavities in Galaxy Clusters},
  author = {Guo, Fulai and Mathews, William G.},
  year = 2011,
  month = feb,
  journal = {The Astrophysical Journal},
  volume = {728},
  number = {2},
  pages = {121},
  issn = {0004-637X, 1538-4357},
  doi = {10.1088/0004-637X/728/2/121},
  urldate = {2025-06-20},
  langid = {english}
}

@article{Hardcastle2013,
  title = {Numerical Modelling of the Lobes of Radio Galaxies in Cluster Environments},
  author = {Hardcastle, M. J. and Krause, M. G. H.},
  year = 2013,
  month = mar,
  journal = {Monthly Notices of the Royal Astronomical Society},
  volume = {430},
  number = {1},
  pages = {174--196},
  issn = {1365-2966, 0035-8711},
  doi = {10.1093/mnras/sts564},
  urldate = {2025-04-15},
  langid = {english}
}

@article{Hardcastle2014,
  title = {Numerical Modelling of the Lobes of Radio Galaxies in Cluster Environments -- {{II}}. {{Magnetic}} Field Configuration and Observability},
  author = {Hardcastle, M. J. and Krause, M. G. H.},
  year = 2014,
  month = sep,
  journal = {Monthly Notices of the Royal Astronomical Society},
  volume = {443},
  number = {2},
  pages = {1482--1499},
  issn = {0035-8711},
  doi = {10.1093/mnras/stu1229},
  urldate = {2025-01-14}
}

@article{Heckman1985,
  title = {The Kinematics of Stars and Gas in Radio Galaxies.},
  author = {Heckman, T. M. and Illingworth, G. D. and Miley, G. K. and {van Breugel}, W. J. M.},
  year = 1985,
  month = dec,
  journal = {The Astrophysical Journal},
  volume = {299},
  pages = {41--58},
  publisher = {IOP},
  issn = {0004-637X},
  doi = {10.1086/163681},
  urldate = {2026-06-02}
}

@article{Hlavacek-Larrondo2012,
  title = {Extreme {{AGN}} Feedback in the {{MAssive Cluster Survey}}: A Detailed Study of {{X-ray}} Cavities at Z{$>$}0.3},
  shorttitle = {Extreme {{AGN}} Feedback in the {{MAssive Cluster Survey}}},
  author = {{Hlavacek-Larrondo}, J. and Fabian, A. C. and Edge, A. C. and Ebeling, H. and Sanders, J. S. and Hogan, M. T. and Taylor, G. B.},
  year = 2012,
  month = apr,
  journal = {Monthly Notices of the Royal Astronomical Society},
  volume = {421},
  pages = {1360--1384},
  publisher = {OUP},
  issn = {0035-8711},
  doi = {10.1111/j.1365-2966.2011.20405.x},
  urldate = {2026-06-16}
}

@article{Hlavacek-Larrondo2015,
  title = {X-{{RAY CAVITIES IN A SAMPLE OF}} 83 {{SPT-SELECTED CLUSTERS OF GALAXIES}}: {{TRACING THE EVOLUTION OF AGN FEEDBACK IN CLUSTERS OF GALAXIES OUT TO}} z = 1.2},
  shorttitle = {X-{{RAY CAVITIES IN A SAMPLE OF}} 83 {{SPT-SELECTED CLUSTERS OF GALAXIES}}},
  author = {{Hlavacek-Larrondo}, J. and McDonald, M. and Benson, B. A. and Forman, W. R. and Allen, S. W. and Bleem, L. E. and Ashby, M. L. N. and Bocquet, S. and Brodwin, M. and Dietrich, J. P. and Jones, C. and Liu, J. and Reichardt, C. L. and Saliwanchik, B. R. and Saro, A. and Schrabback, T. and Song, J. and Stalder, B. and Vikhlinin, A. and Zenteno, A.},
  year = 2015,
  month = may,
  journal = {The Astrophysical Journal},
  volume = {805},
  number = {1},
  pages = {35},
  publisher = {The American Astronomical Society},
  issn = {0004-637X},
  doi = {10.1088/0004-637X/805/1/35},
  urldate = {2026-06-16},
  langid = {english}
}

@incollection{Hlavacek-Larrondo2022,
  title = {{{AGN Feedback}} in {{Groups}} and {{Clusters}} of {{Galaxies}}},
  booktitle = {Handbook of {{X-ray}} and {{Gamma-ray Astrophysics}}},
  author = {{Hlavacek-Larrondo}, Julie and Li, Yuan and Churazov, Eugene},
  year = 2022,
  pages = {1--66},
  publisher = {Springer, Singapore},
  doi = {10.1007/978-981-16-4544-0-122-1},
  urldate = {2026-04-13},
  isbn = {978-981-16-4544-0},
  langid = {english}
}

@ARTICLE{Jlassi2026a,
       author = {{Jlassi}, L{\'e}na and {Weinberger}, Rainer and {Pfrommer}, Christoph and {Werhahn}, Maria and {Whittingham}, Joseph and {Girichidis}, Philipp},
        title = "{Simulating cosmic ray electron spectra and radio emission from an active galactic nucleus jet outburst in a cool-core cluster}",
      journal = {\aap},
         year = 2026,
        month = jun,
       volume = {710},
          eid = {A184},
        pages = {A184},
          doi = {10.1051/0004-6361/202558626},
archivePrefix = {arXiv},
       eprint = {2601.10787},
 primaryClass = {astro-ph.GA},
       adsurl = {https://ui.adsabs.harvard.edu/abs/2026A&A...710A.184J}
}

@ARTICLE{Diehl2008,
       author = {{Diehl}, Steven and {Li}, Hui and {Fryer}, Christopher L. and {Rafferty}, David},
        title = "{Constraining the Nature of X-Ray Cavities in Clusters and Galaxies}",
      journal = {\apj},
         year = 2008,
        month = nov,
       volume = {687},
       number = {1},
        pages = {173-192},
          doi = {10.1086/591310},
archivePrefix = {arXiv},
       eprint = {0801.1825},
 primaryClass = {astro-ph},
       adsurl = {https://ui.adsabs.harvard.edu/abs/2008ApJ...687..173D}
}

@ARTICLE{Dong2010,
       author = {{Dong}, Ruobing and {Rasmussen}, Jesper and {Mulchaey}, John S.},
        title = "{A Systematic Search for X-ray Cavities in the Hot Gas of Galaxy Groups}",
      journal = {\apj},
         year = 2010,
        month = apr,
       volume = {712},
       number = {2},
        pages = {883-900},
          doi = {10.1088/0004-637X/712/2/883},
archivePrefix = {arXiv},
       eprint = {1002.2218},
 primaryClass = {astro-ph.CO},
       adsurl = {https://ui.adsabs.harvard.edu/abs/2010ApJ...712..883D}
}

@ARTICLE{Shin2016,
       author = {{Shin}, Jaejin and {Woo}, Jong-Hak and {Mulchaey}, John S.},
        title = "{A Systematic Search for X-Ray Cavities in Galaxy Clusters, Groups, and Elliptical Galaxies}",
      journal = {\apjs},
         year = 2016,
        month = dec,
       volume = {227},
       number = {2},
          eid = {31},
        pages = {31},
          doi = {10.3847/1538-4365/227/2/31},
archivePrefix = {arXiv},
       eprint = {1610.03487},
 primaryClass = {astro-ph.CO},
       adsurl = {https://ui.adsabs.harvard.edu/abs/2016ApJS..227...31S}
}

@misc{Jlassi2026b,
  title = {Simulating Realistic Radio Morphologies of {{Fanaroff-Riley I}} Jets in a Self-Regulating Cool-Core Cluster},
  author = {Jlassi, L{\'e}na and Weinberger, Rainer and Pfrommer, Christoph and Werhahn, Maria and Whittingham, Joseph and Girichidis, Philipp},
  year = 2026,
  month = jun,
  number = {arXiv:2606.04084},
  eprint = {2606.04084},
  primaryclass = {astro-ph.GA},
  publisher = {arXiv},
  doi = {10.48550/arXiv.2606.04084},
  urldate = {2026-06-11},
  archiveprefix = {arXiv}
}

@article{Kokotanekov2017,
  title = {{{LOFAR MSSS}}: {{The}} Scaling Relation between {{AGN}} Cavity Power and Radio Luminosity at Low Radio Frequencies},
  shorttitle = {{{LOFAR MSSS}}},
  author = {Kokotanekov, G. and Wise, M. and Heald, G. H. and McKean, J. P. and B{\^i}rzan, L. and Rafferty, D. A. and Godfrey, L. E. H. and De Vries, M. and Intema, H. T. and Broderick, J. W. and Hardcastle, M. J. and Bonafede, A. and Clarke, A. O. and Van Weeren, R. J. and R{\"o}ttgering, H. J. A. and Pizzo, R. and Iacobelli, M. and Orr{\'u}, E. and Shulevski, A. and Riseley, C. J. and Breton, R. P. and {Nikiel-Wroczy{\'n}ski}, B. and Sridhar, S. S. and Stewart, A. J. and Rowlinson, A. and Van Der Horst, A. J. and Harwood, J. J. and G{\"u}rkan, G. and Carbone, D. and {Pandey-Pommier}, M. and Tasse, C. and Scaife, A. M. M. and Pratley, L. and Ferrari, C. and Croston, J. H. and Pandey, V. N. and Jurusik, W. and Mulcahy, D. D.},
  year = 2017,
  month = sep,
  journal = {Astronomy \& Astrophysics},
  volume = {605},
  pages = {A48},
  issn = {0004-6361, 1432-0746},
  doi = {10.1051/0004-6361/201730940},
  urldate = {2026-02-10},
  langid = {english}
}

@article{Kolokythas2015,
  title = {New Insights into the Evolution of the {{FR I}} Radio Galaxy {{3C}} 270 ({{NGC}} 4261) from {{VLA}} and {{GMRT}} Radio Observations},
  author = {Kolokythas, Konstantinos and O'Sullivan, Ewan and Giacintucci, Simona and Raychaudhury, Somak and {Ishwara-Chandra}, C. H. and Worrall, Diana M. and Birkinshaw, Mark},
  year = 2015,
  month = jun,
  journal = {Monthly Notices of the Royal Astronomical Society},
  volume = {450},
  number = {2},
  pages = {1732--1744},
  issn = {1365-2966, 0035-8711},
  doi = {10.1093/mnras/stv665},
  urldate = {2025-04-14},
  langid = {english}
}

@article{Luo2010,
  title = {The Evolution of Extragalactic Radio Sources},
  author = {Luo, Qinghuan and Sadler, Elaine M.},
  year = 2010,
  month = apr,
  journal = {The Astrophysical Journal},
  volume = {713},
  number = {1},
  pages = {398--409},
  issn = {0004-637X, 1538-4357},
  doi = {10.1088/0004-637X/713/1/398},
  urldate = {2025-02-04},
  langid = {english}
}

@article{Mahatma2023,
  title = {A Low-Frequency Sub-Arcsecond View of Powerful Radio Galaxies in Rich-Cluster Environments: {{3C}}\,34 and {{3C}}\,320},
  shorttitle = {A Low-Frequency Sub-Arcsecond View of Powerful Radio Galaxies in Rich-Cluster Environments},
  author = {Mahatma, V H and Basu, A and Hardcastle, M J and Morabito, L K and {van~Weeren}, R J},
  year = 2023,
  month = apr,
  journal = {Monthly Notices of the Royal Astronomical Society},
  volume = {520},
  number = {3},
  pages = {4427--4442},
  issn = {0035-8711},
  doi = {10.1093/mnras/stad395},
  urldate = {2025-06-19}
}

@article{Mathews2006,
  title = {Heating Cooling Flows with Weak Shock Waves},
  author = {Mathews, William G. and Faltenbacher, Andreas and Brighenti, Fabrizio},
  year = 2006,
  month = feb,
  journal = {The Astrophysical Journal},
  volume = {638},
  number = {2},
  pages = {659--667},
  issn = {0004-637X, 1538-4357},
  doi = {10.1086/499119},
  urldate = {2025-01-06},
  langid = {english}
}

@article{McNamara2000,
  title = {Chandra X-Ray Observations of the Hydra a Cluster: {{An}} Interaction between the Radio Source and the x-Ray--Emitting Gas},
  author = {McNamara, B R and Wise, M and Nulsen, P E J and David, L P and Sarazin, C L and Bautz, M and Markevitch, M and Vikhlinin, A and Forman, W R and Jones, C and Harris, D E},
  year = 2000,
  month = may,
  volume = {534},
  langid = {english}
}

@article{McNamara2012,
  title = {Mechanical Feedback from Active Galactic Nuclei in Galaxies, Groups and Clusters},
  author = {McNamara, B R and Nulsen, P E J},
  year = 2012,
  month = may,
  journal = {New Journal of Physics},
  volume = {14},
  number = {5},
  pages = {055023},
  issn = {1367-2630},
  doi = {10.1088/1367-2630/14/5/055023},
  urldate = {2023-04-11},
  langid = {english}
}

@article{Murgia2011,
  title = {Dying Radio Galaxies in Clusters},
  author = {Murgia, M. and Parma, P. and Mack, K.-H. and De Ruiter, H. R. and Fanti, R. and Govoni, F. and Tarchi, A. and Giacintucci, S. and Markevitch, M.},
  year = 2011,
  month = feb,
  journal = {Astronomy \& Astrophysics},
  volume = {526},
  pages = {A148},
  issn = {0004-6361, 1432-0746},
  doi = {10.1051/0004-6361/201015302},
  urldate = {2025-04-15},
  langid = {english}
}

@article{Navarro1997,
  title = {A Universal Density Profile from Hierarchical Clustering},
  author = {Navarro, Julio F. and Frenk, Carlos S. and White, Simon D. M.},
  year = 1997,
  month = dec,
  journal = {The Astrophysical Journal},
  volume = {490},
  number = {2},
  pages = {493},
  publisher = {IOP Publishing},
  issn = {0004-637X},
  doi = {10.1086/304888},
  urldate = {2025-01-06},
  langid = {english}
}

@article{Ohmura2023b,
  title = {Simulations of Two-Temperature Jets in Galaxy Clusters: {{I}}. {{Effect}} of Jet Magnetization on Dynamics and Electron Heating},
  shorttitle = {Simulations of Two-Temperature Jets in Galaxy Clusters},
  author = {Ohmura, T. and Machida, M.},
  year = 2023,
  month = nov,
  journal = {Astronomy \& Astrophysics},
  volume = {679},
  pages = {A160},
  issn = {0004-6361, 1432-0746},
  doi = {10.1051/0004-6361/202244690},
  urldate = {2025-10-09},
  copyright = {https://creativecommons.org/licenses/by/4.0},
  langid = {english}
}

@misc{Olivares2023,
  title = {X-Ray Cavity Dynamics and Their Role in the Gas Precipitation in Planck Sunyaev-Zeldovich ({{SZ}}) Selected Clusters},
  author = {Olivares, V. and Su, Y. and Forman, W. and Gaspari, M. and {Andrade-Santos}, F. and Salome, P. and Nulsen, P. and Edge, A. and Combes, F. and Jones, C.},
  year = 2023,
  month = jun,
  number = {arXiv:2306.09829},
  eprint = {2306.09829},
  primaryclass = {astro-ph},
  publisher = {arXiv},
  urldate = {2023-06-21},
  archiveprefix = {arXiv}
}

@article{OSullivan2011,
  title = {{{HEATING THE HOT ATMOSPHERES OF GALAXY GROUPS AND CLUSTERS WITH CAVITIES}}: {{THE RELATIONSHIP BETWEEN JET POWER AND LOW-FREQUENCY RADIO EMISSION}}},
  shorttitle = {{{HEATING THE HOT ATMOSPHERES OF GALAXY GROUPS AND CLUSTERS WITH CAVITIES}}},
  author = {O'Sullivan, E. and Giacintucci, S. and David, L. P. and Gitti, M. and Vrtilek, J. M. and Raychaudhury, S. and Ponman, T. J.},
  year = 2011,
  month = jul,
  journal = {The Astrophysical Journal},
  volume = {735},
  number = {1},
  pages = {11},
  issn = {0004-637X, 1538-4357},
  doi = {10.1088/0004-637X/735/1/11},
  urldate = {2025-10-14},
  langid = {english}
}

@article{Pakmor2013,
  title = {Simulations of Magnetic Fields in Isolated Disc Galaxies},
  author = {Pakmor, R{\"u}diger and Springel, Volker},
  year = 2013,
  month = jun,
  journal = {Monthly Notices of the Royal Astronomical Society},
  volume = {432},
  number = {1},
  pages = {176--193},
  issn = {1365-2966, 0035-8711},
  doi = {10.1093/mnras/stt428},
  urldate = {2025-01-17},
  langid = {english}
}

@article{Pakmor2016a,
  title = {Improving the Convergence Properties of the Moving-Mesh Code {{AREPO}}},
  author = {Pakmor, R{\"u}diger and Springel, Volker and Bauer, Andreas and Mocz, Philip and Munoz, Diego J. and Ohlmann, Sebastian T. and Schaal, Kevin and Zhu, Chenchong},
  year = 2016,
  month = jan,
  journal = {Monthly Notices of the Royal Astronomical Society},
  volume = {455},
  number = {1},
  pages = {1134--1143},
  issn = {1365-2966, 0035-8711},
  doi = {10.1093/mnras/stv2380},
  urldate = {2025-03-06},
  langid = {english}
}

@article{Pedlar1990,
  title = {The Radio Structure of {{NGC}} 1275.},
  author = {Pedlar, A. and Ghataure, H. S. and Davies, R. D. and Harrison, B. A. and Perley, R. and Crane, P. C. and Unger, S. W.},
  year = 1990,
  month = oct,
  journal = {Monthly Notices of the Royal Astronomical Society},
  volume = {246},
  pages = {477},
  publisher = {OUP},
  issn = {0035-8711},
  urldate = {2025-01-23}
}

@article{Peterson2006,
  title = {X-Ray Spectroscopy of Cooling Clusters},
  author = {Peterson, J. R. and Fabian, A. C.},
  year = 2006,
  month = apr,
  journal = {Physics Reports},
  volume = {427},
  number = {1},
  eprint = {astro-ph/0512549},
  pages = {1--39},
  issn = {03701573},
  doi = {10.1016/j.physrep.2005.12.007},
  urldate = {2023-04-11},
  archiveprefix = {arXiv},
  langid = {english}
}

@article{Pfrommer2012,
  title = {{{THE COSMOLOGICAL IMPACT}} of {{LUMINOUS TeV BLAZARS}}. {{III}}. {{IMPLICATIONS}} for {{GALAXY CLUSTERS}} and the {{FORMATION}} of {{DWARF GALAXIES}}},
  author = {Pfrommer, Christoph and Chang, Philip and Broderick, Avery E.},
  year = 2012,
  month = jun,
  journal = {The Astrophysical Journal},
  volume = {752},
  number = {1},
  pages = {24},
  issn = {0004-637X, 1538-4357},
  doi = {10.1088/0004-637X/752/1/24},
  urldate = {2023-04-11},
  langid = {english}
}

@article{Pfrommer2017,
  title = {Simulating Cosmic Ray Physics on a Moving Mesh},
  author = {Pfrommer, C. and Pakmor, R. and Schaal, K. and Simpson, C. M. and Springel, V.},
  year = 2017,
  month = mar,
  journal = {Monthly Notices of the Royal Astronomical Society},
  volume = {465},
  number = {4},
  eprint = {1604.07399},
  primaryclass = {astro-ph},
  pages = {4500--4529},
  issn = {0035-8711, 1365-2966},
  doi = {10.1093/mnras/stw2941},
  urldate = {2023-04-11},
  archiveprefix = {arXiv},
  langid = {english}
}

@article{Pillepich2018,
  title = {Simulating Galaxy Formation with the {{IllustrisTNG}} Model},
  author = {Pillepich, Annalisa and Springel, Volker and Nelson, Dylan and Genel, Shy and Naiman, Jill and Pakmor, R{\"u}diger and Hernquist, Lars and Torrey, Paul and Vogelsberger, Mark and Weinberger, Rainer and Marinacci, Federico},
  year = 2018,
  month = jan,
  journal = {Monthly Notices of the Royal Astronomical Society},
  volume = {473},
  number = {3},
  pages = {4077--4106},
  issn = {0035-8711},
  doi = {10.1093/mnras/stx2656},
  urldate = {2026-04-21}
}

@misc{Plsek2023,
  title = {{{CAvity}} Detection Tool ({{CADET}}): {{Pipeline}} for Automatic Detection of x-Ray Cavities in Hot Galactic and Cluster Atmospheres},
  shorttitle = {{{CAvity}} Detection Tool ({{CADET}})},
  author = {Pl{\v s}ek, Tom{\'a}{\v s} and Werner, Norbert and Topinka, Martin and Simionescu, Aurora},
  year = 2023,
  month = apr,
  number = {arXiv:2304.05457},
  eprint = {2304.05457},
  primaryclass = {astro-ph},
  publisher = {arXiv},
  urldate = {2023-04-14},
  archiveprefix = {arXiv}
}

@misc{Prunier2024,
  title = {X-Ray Cavities in {{TNG-cluster}}: {{AGN}} Phenomena in the Full Cosmological Context},
  shorttitle = {X-Ray Cavities in {{TNG-cluster}}},
  author = {Prunier, Marine and {Hlavacek-Larrondo}, Julie and Pillepich, Annalisa and Lehle, Katrin and Nelson, Dylan},
  year = 2024,
  month = oct,
  number = {arXiv:2410.21366},
  eprint = {2410.21366},
  primaryclass = {astro-ph},
  publisher = {arXiv},
  doi = {10.48550/arXiv.2410.21366},
  urldate = {2024-11-25},
  archiveprefix = {arXiv},
  langid = {english}
}

@article{Prunier2025a,
  title = {X-Ray Cavities in {{TNG-Cluster}}: A Direct Comparison to Observations},
  shorttitle = {X-Ray Cavities in {{TNG-Cluster}}},
  author = {Prunier, Marine and Pillepich, Annalisa and {Hlavacek-Larrondo}, Julie and Nelson, Dylan},
  year = 2025,
  month = may,
  journal = {Monthly Notices of the Royal Astronomical Society},
  volume = {539},
  number = {2},
  pages = {1040--1064},
  issn = {0035-8711},
  doi = {10.1093/mnras/staf525},
  urldate = {2025-10-01}
}

@article{Rafferty2006,
  title = {The Feedback-regulated Growth of Black Holes and Bulges through Gas Accretion and Starbursts in Cluster Central Dominant Galaxies},
  author = {Rafferty, D. A. and McNamara, B. R. and Nulsen, P. E. J. and Wise, M. W.},
  year = 2006,
  month = nov,
  journal = {The Astrophysical Journal},
  volume = {652},
  number = {1},
  pages = {216--231},
  issn = {0004-637X, 1538-4357},
  doi = {10.1086/507672},
  urldate = {2024-04-29},
  langid = {english}
}

@article{Reiprich2002,
  title = {The {{Mass Function}} of an {{X-Ray Flux-limited Sample}} of {{Galaxy Clusters}}},
  author = {Reiprich, Thomas H. and B{\"o}hringer, Hans},
  year = 2002,
  month = mar,
  journal = {The Astrophysical Journal},
  volume = {567},
  number = {2},
  pages = {716},
  publisher = {IOP Publishing},
  issn = {0004-637X},
  doi = {10.1086/338753},
  urldate = {2026-03-13},
  langid = {english}
}

@book{Rybicki1986,
  title = {Radiative Processes in Astrophysics},
  author = {Rybicki, George B. and Lightman, Alan P.},
  year = 1986,
  month = jun,
  journal = {Radiative Processes in Astrophysics},
  publisher = {Wiley},
  address = {New York, NY},
  urldate = {2025-04-28}
}

@article{Sabater2019,
  title = {The {{LoTSS}} View of Radio {{AGN}} in the Local Universe: {{The}} Most Massive Galaxies Are Always Switched On},
  shorttitle = {The {{LoTSS}} View of Radio {{AGN}} in the Local Universe},
  author = {Sabater, J. and Best, P. N. and Hardcastle, M. J. and Shimwell, T. W. and Tasse, C. and Williams, W. L. and Br{\"u}ggen, M. and Cochrane, R. K. and Croston, J. H. and De Gasperin, F. and Duncan, K. J. and G{\"u}rkan, G. and Mechev, A. P. and Morabito, L. K. and Prandoni, I. and R{\"o}ttgering, H. J. A. and Smith, D. J. B. and Harwood, J. J. and Mingo, B. and Mooney, S. and Saxena, A.},
  year = 2019,
  month = feb,
  journal = {Astronomy \& Astrophysics},
  volume = {622},
  pages = {A17},
  issn = {0004-6361, 1432-0746},
  doi = {10.1051/0004-6361/201833883},
  urldate = {2025-04-17},
  copyright = {https://www.edpsciences.org/en/authors/copyright-and-licensing},
  langid = {english}
}

@article{Sani2018,
  title = {{{NGC}} 1275: {{An Outlier}} of the {{Black Hole-Host Scaling Relations}}},
  shorttitle = {{{NGC}} 1275},
  author = {Sani, Eleonora and Ricci, Federica and La Franca, Fabio and Bianchi, Stefano and Bongiorno, Angela and Brusa, Marcella and Marconi, Alessandro and Onori, Francesca and Shankar, Francesco and Vignali, Cristian},
  year = 2018,
  month = feb,
  journal = {Frontiers in Astronomy and Space Sciences},
  volume = {5},
  publisher = {Frontiers},
  issn = {2296-987X},
  doi = {10.3389/fspas.2018.00002},
  urldate = {2026-03-13},
  langid = {english}
}

@article{Shulevski2017,
  title = {Radiative Age Mapping of the Remnant Radio Galaxy {{B2}} 0924+30: The {{LOFAR}} Perspective},
  shorttitle = {Radiative Age Mapping of the Remnant Radio Galaxy {{B2}} 0924+30},
  author = {Shulevski, A. and Morganti, R. and Harwood, J. J. and Barthel, P. D. and Jamrozy, M. and Brienza, M. and Brunetti, G. and R{\"o}ttgering, H. J. A. and Murgia, M. and White, G. J. and Croston, J. H. and Br{\"u}ggen, M.},
  year = 2017,
  month = apr,
  journal = {Astronomy \& Astrophysics},
  volume = {600},
  pages = {A65},
  issn = {0004-6361, 1432-0746},
  doi = {10.1051/0004-6361/201630008},
  urldate = {2025-04-14},
  langid = {english}
}

@article{Smith2021,
  title = {Three-Dimensional Simulations of x-Ray Cavities Inflated by Radio Galaxies},
  author = {Smith, Michael D and Donohoe, Justin},
  year = 2021,
  month = mar,
  journal = {Monthly Notices of the Royal Astronomical Society},
  volume = {502},
  number = {1},
  pages = {423--435},
  issn = {0035-8711},
  doi = {10.1093/mnras/stab044},
  urldate = {2025-01-14}
}

@article{Springel2003,
  title = {Cosmological Smoothed Particle Hydrodynamics Simulations: A Hybrid Multiphase Model for Star Formation},
  shorttitle = {Cosmological Smoothed Particle Hydrodynamics Simulations},
  author = {Springel, V. and Hernquist, L.},
  year = 2003,
  month = feb,
  journal = {Monthly Notices of the Royal Astronomical Society},
  volume = {339},
  number = {2},
  pages = {289--311},
  issn = {0035-8711, 1365-2966},
  doi = {10.1046/j.1365-8711.2003.06206.x},
  urldate = {2023-10-06},
  langid = {english}
}

@article{Springel2010,
  title = {E Pur Si Muove: {{Galiliean-invariant}} Cosmological Hydrodynamical Simulations on a Moving Mesh},
  shorttitle = {E Pur Si Muove},
  author = {Springel, Volker},
  year = 2010,
  month = jan,
  journal = {Monthly Notices of the Royal Astronomical Society},
  volume = {401},
  number = {2},
  eprint = {0901.4107},
  primaryclass = {astro-ph},
  pages = {791--851},
  issn = {00358711, 13652966},
  doi = {10.1111/j.1365-2966.2009.15715.x},
  urldate = {2023-04-11},
  archiveprefix = {arXiv},
  langid = {english}
}

@article{Timmerman2022,
  title = {Measuring Cavity Powers of Active Galactic Nuclei in Clusters Using a Hybrid X-Ray--Radio Method: A New Window on Feedback Opened by Subarcsecond {{LOFAR-VLBI}} Observations},
  shorttitle = {Measuring Cavity Powers of Active Galactic Nuclei in Clusters Using a Hybrid X-Ray--Radio Method},
  author = {Timmerman, R. and Van Weeren, R. J. and Botteon, A. and R{\"o}ttgering, H. J. A. and McNamara, B. R. and Sweijen, F. and B{\^i}rzan, L. and Morabito, L. K.},
  year = 2022,
  month = dec,
  journal = {Astronomy \& Astrophysics},
  volume = {668},
  pages = {A65},
  issn = {0004-6361, 1432-0746},
  doi = {10.1051/0004-6361/202243936},
  urldate = {2025-06-19},
  copyright = {https://creativecommons.org/licenses/by/4.0},
  langid = {english}
}

@article{Timmerman2024,
  title = {The First High-Redshift Cavity Power Measurements of Cool-Core Galaxy Clusters with the International {{LOFAR}} Telescope},
  author = {Timmerman, R. and Van Weeren, R. J. and Botteon, A. and R{\"o}ttgering, H. J. A. and Morabito, L. K. and Sweijen, F.},
  year = 2024,
  month = jul,
  journal = {Astronomy \& Astrophysics},
  volume = {687},
  pages = {A31},
  issn = {0004-6361, 1432-0746},
  doi = {10.1051/0004-6361/202347974},
  urldate = {2025-06-19},
  copyright = {https://creativecommons.org/licenses/by/4.0},
  langid = {english}
}

@article{Vogelsberger2013,
  title = {A Model for Cosmological Simulations of Galaxy Formation Physics},
  author = {Vogelsberger, Mark and Genel, Shy and Sijacki, Debora and Torrey, Paul and Springel, Volker and Hernquist, Lars},
  year = 2013,
  month = dec,
  journal = {Monthly Notices of the Royal Astronomical Society},
  volume = {436},
  number = {4},
  eprint = {1305.2913},
  primaryclass = {astro-ph},
  pages = {3031--3067},
  issn = {1365-2966, 0035-8711},
  doi = {10.1093/mnras/stt1789},
  urldate = {2023-04-11},
  archiveprefix = {arXiv},
  langid = {english}
}

@article{Weber2025,
  title = {{{CRexit}}: {{How}} Different Cosmic Ray Transport Modes Affect Thermal Instability in the Circumgalactic Medium},
  shorttitle = {{{CRexit}}},
  author = {Weber, M. and Thomas, T. and Pfrommer, C. and Pakmor, R.},
  year = 2025,
  month = jun,
  journal = {Astronomy and Astrophysics},
  volume = {698},
  pages = {A125},
  publisher = {EDP},
  issn = {0004-6361},
  doi = {10.1051/0004-6361/202553954},
  urldate = {2026-06-11}
}

@article{Weinberger2023,
  title = {Active Galactic Nucleus Jet Feedback in Hydrostatic Haloes},
  author = {Weinberger, Rainer and Su, Kung-Yi and Ehlert, Kristian and Pfrommer, Christoph and Hernquist, Lars and Bryan, Greg L and Springel, Volker and Li, Yuan and Burkhart, Blakesley and Choi, Ena and {Faucher-Gigu{\`e}re}, Claude-Andr{\'e}},
  year = 2023,
  month = may,
  journal = {Monthly Notices of the Royal Astronomical Society},
  volume = {523},
  number = {1},
  pages = {1104--1125},
  issn = {0035-8711, 1365-2966},
  doi = {10.1093/mnras/stad1396},
  urldate = {2025-01-06},
  copyright = {https://academic.oup.com/journals/pages/open\_access/funder\_policies/chorus/standard\_publication\_model},
  langid = {english}
}

@ARTICLE{Weinberger2026,
       author = {{Weinberger}, R. and {Pfrommer}, C.},
        title = "{How supermassive black holes shape central entropies in galaxy clusters}",
      journal = {\aap},
         year = 2026,
        month = feb,
       volume = {706},
          eid = {L13},
        pages = {L13},
          doi = {10.1051/0004-6361/202558710},
archivePrefix = {arXiv},
       eprint = {2601.20932},
 primaryClass = {astro-ph.GA},
       adsurl = {https://ui.adsabs.harvard.edu/abs/2026A&A...706L..13W}
}

@inproceedings{Weisskopf2000,
  title = {Chandra {{X-ray Observatory}} ({{CXO}}): Overview},
  shorttitle = {Chandra {{X-ray Observatory}} ({{CXO}})},
  booktitle = {Astronomical {{Telescopes}} and {{Instrumentation}}},
  author = {Weisskopf, Martin C. and Tananbaum, Harvey D. and Van Speybroeck, Leon P. and O'Dell, Stephen L.},
  editor = {Truemper, Joachim E. and Aschenbach, Bernd},
  year = 2000,
  month = jul,
  pages = {2--16},
  address = {Munich, Germany},
  doi = {10.1117/12.391545},
  urldate = {2026-05-27},
  langid = {english}
}

@article{Werhahn2021c,
  title = {Cosmic Rays and Non-Thermal Emission in Simulated Galaxies: {{III}}. Probing Cosmic Ray Calorimetry with Radio Spectra and the {{FIR-radio}} Correlation},
  shorttitle = {Cosmic Rays and Non-Thermal Emission in Simulated Galaxies},
  author = {Werhahn, Maria and Pfrommer, Christoph and Girichidis, Philipp},
  year = 2021,
  month = oct,
  journal = {Monthly Notices of the Royal Astronomical Society},
  volume = {508},
  number = {3},
  eprint = {2105.12134},
  primaryclass = {astro-ph},
  pages = {4072--4095},
  issn = {0035-8711, 1365-2966},
  doi = {10.1093/mnras/stab2535},
  urldate = {2023-04-11},
  archiveprefix = {arXiv},
  langid = {english}
}

@phdthesis{Whittingham2025,
       author = {Whittingham, Joseph},
        title = "{Merging galaxies and clusters: Insights into the role of magnetic fields and the physics of radio relics}",
       school = {University of Potsdam},
         year = 2025,
        month = mar,
         date = {2025-03-28},
          doi = {10.25932/publishup-67622},
          urn = {urn:nbn:de:kobv:517-opus4-676229},
       adsurl = {https://ui.adsabs.harvard.edu/abs/2025PhDT.......132W},
   repository = {https://publishup.uni-potsdam.de/frontdoor/index/index/docId/67622}
}

@article{Willott1999,
  title = {The Emission Line--Radio Correlation for Radio Sources Using the {{7C Redshift Survey}}},
  author = {Willott, C. J. and Rawlings, S. and Blundell, K. M. and Lacy, M.},
  year = 1999,
  month = nov,
  journal = {Monthly Notices of the Royal Astronomical Society},
  volume = {309},
  number = {4},
  pages = {1017--1033},
  issn = {0035-8711, 1365-2966},
  doi = {10.1046/j.1365-8711.1999.02907.x},
  urldate = {2025-10-14},
  langid = {english}
}

@article{Winner2019,
  title = {Evolution of Cosmic Ray Electron Spectra in Magnetohydrodynamical Simulations},
  author = {Winner, Georg and Pfrommer, Christoph and Girichidis, Philipp and Pakmor, R{\"u}diger},
  year = 2019,
  month = sep,
  journal = {Monthly Notices of the Royal Astronomical Society},
  volume = {488},
  number = {2},
  eprint = {1903.01467},
  primaryclass = {astro-ph},
  pages = {2235--2252},
  issn = {0035-8711, 1365-2966},
  doi = {10.1093/mnras/stz1792},
  urldate = {2023-04-11},
  archiveprefix = {arXiv},
  langid = {english}
}

\begin{appendix}

\section{Non-relativistic bubble filling}\label{appendix:bubble-filling}

\begin{figure}[ht]
	\centering
	\includegraphics[width=.9\columnwidth]{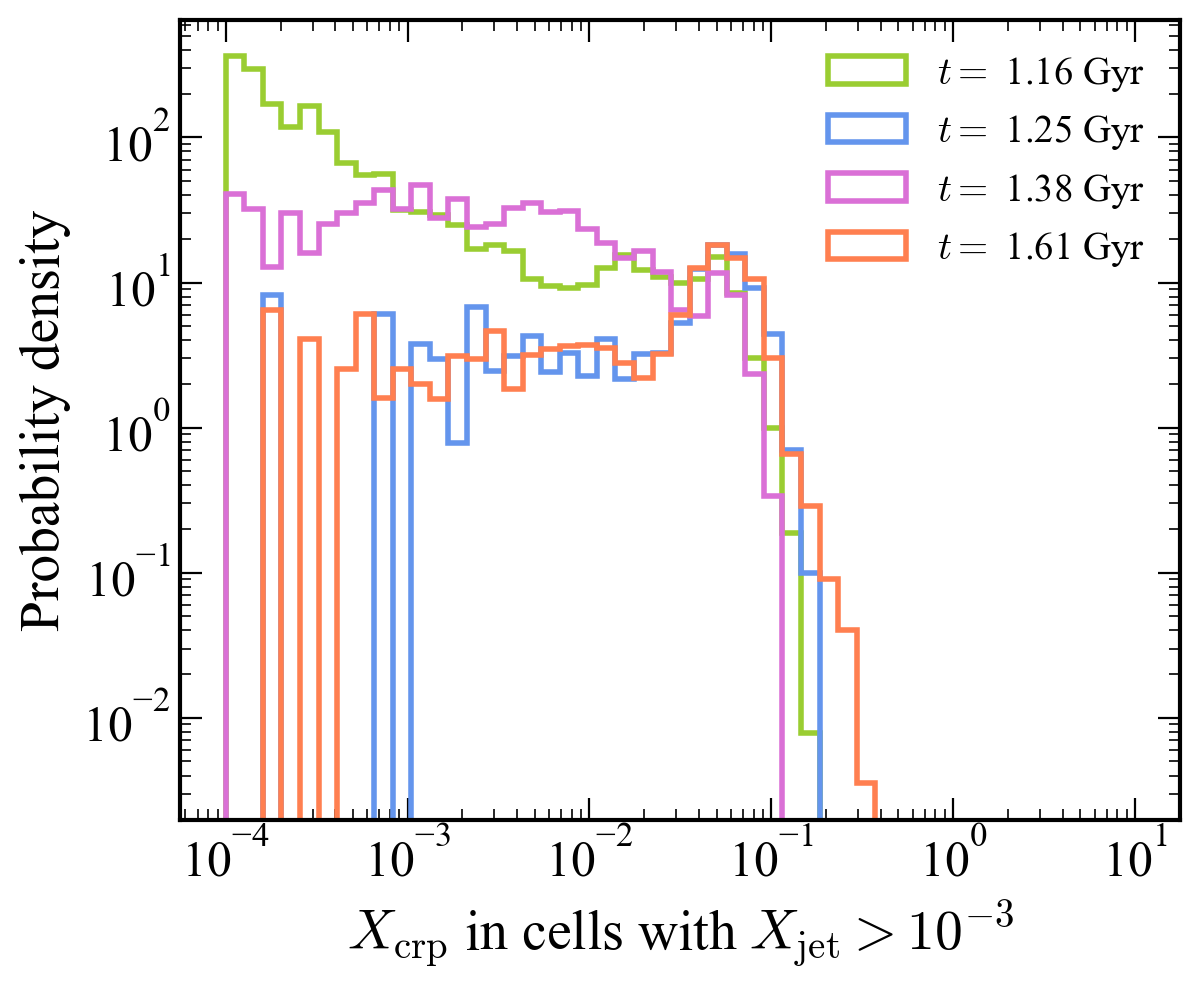}
	\caption{Probability density of the CR proton to thermal pressure ratio $X_{\rmn{crp}}$ inside jets and jet-inflated bubbles (i.e. cells with $X_{\rmn{jet}} > 10^{-3}$), shown at different times. The probability density steeply declines for increasing values of $X_{\rmn{crp}}$ and drops strongly at around 0.1, indicative of a thermally dominated bubble filling.}
	\label{fig:X_crp_histograms}
\end{figure}

In Fig.~\ref{fig:X_crp_histograms}, we show the probability density of the CR proton to thermal pressure ratio $X_{\rmn{crp}}$ at different times. Specifically, we focus on cells contained in the jets and in jet-inflated bubbles, that is cells with $X_{\rmn{jet}} > 10^{-3}$, where $X_{\rmn{jet}}$ is the jet tracer. As described in Sect.~\ref{sec:methods:simulations} and in greater detail in \citetalias{Jlassi2026b}, 10\% of the jet energy is progressively converted into CR proton energy. In the absence of strong loss terms and transport processes beyond advection, the softer equation of state of CR protons should cause adiabatic expanding bubbles to become CR proton-dominated. While this might happen temporarily, leading to some values of $X_{\rmn{crp}}$ reaching above $10^{-1}$ at $t = 1.61$~Gyr, the bulk of the CR energy stays subdominant, likely due to fast diffusive escape of CR protons from the bubbles along the local magnetic field \citep{Weber2025}. This justifies our use of a non-relativistic equation of state for the plasma filling the jet-inflated cavities in Sect.~\ref{sec:methods:cavity-identification}.

\section{The impact of different cavity timescales on cavity-estimated jet powers}\label{appendix:cavity-timescales}

\begin{figure}[ht]
	\centering
	\includegraphics[width=0.9\columnwidth]{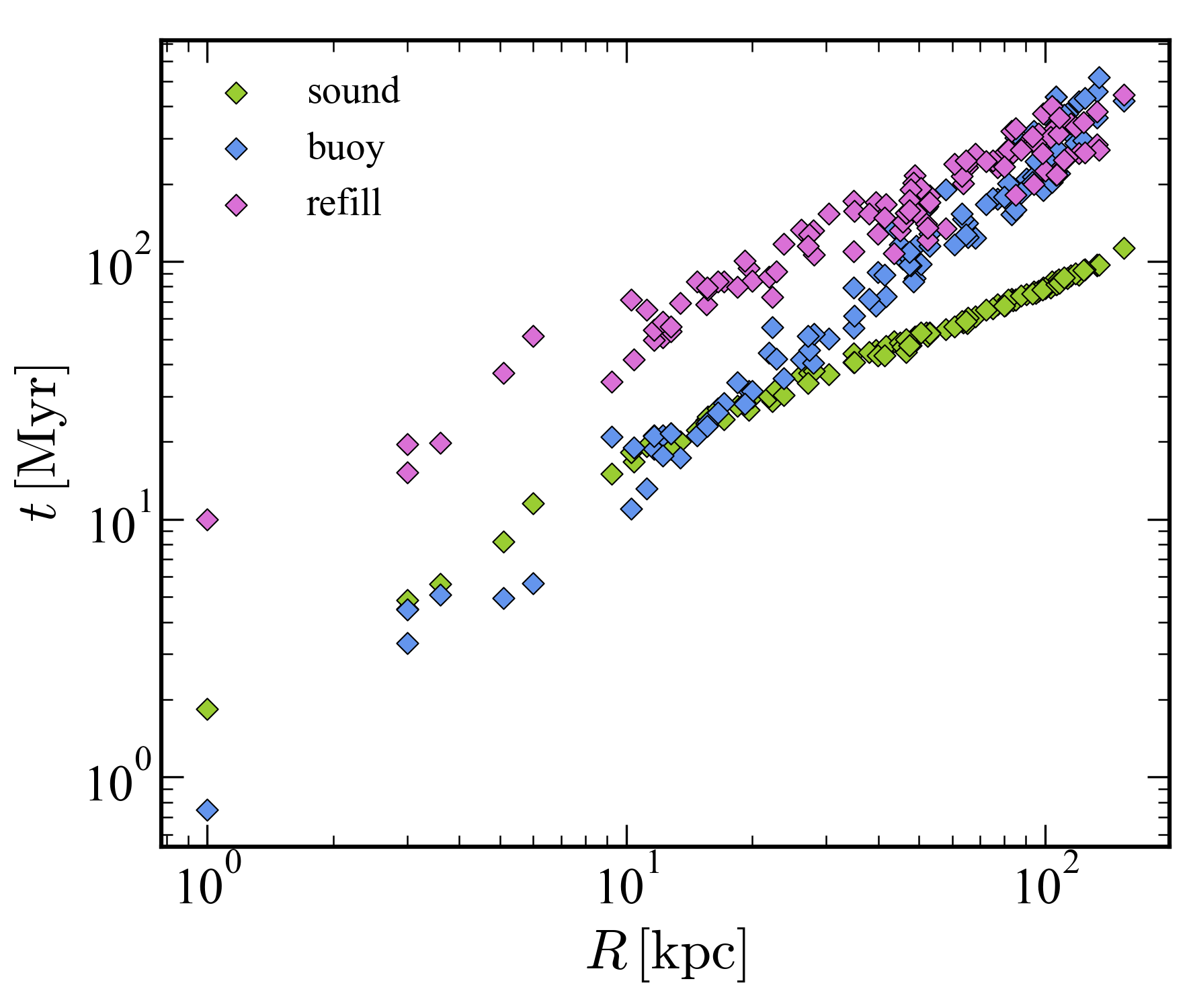}
	\caption{Distribution of cavity timescales against radial cavity position $R$. The sound crossing, buoyancy and refill timescales are shown in green, blue and pink, respectively. Generally, the sound crossing timescale is the shortest, the refill timescale the largest, and the buoyancy timescales lies in between.}
    \label{fig:distribution_cavity_ages}
\end{figure}

\begin{figure}[ht]
	\centering
	\includegraphics[width=1.\columnwidth]{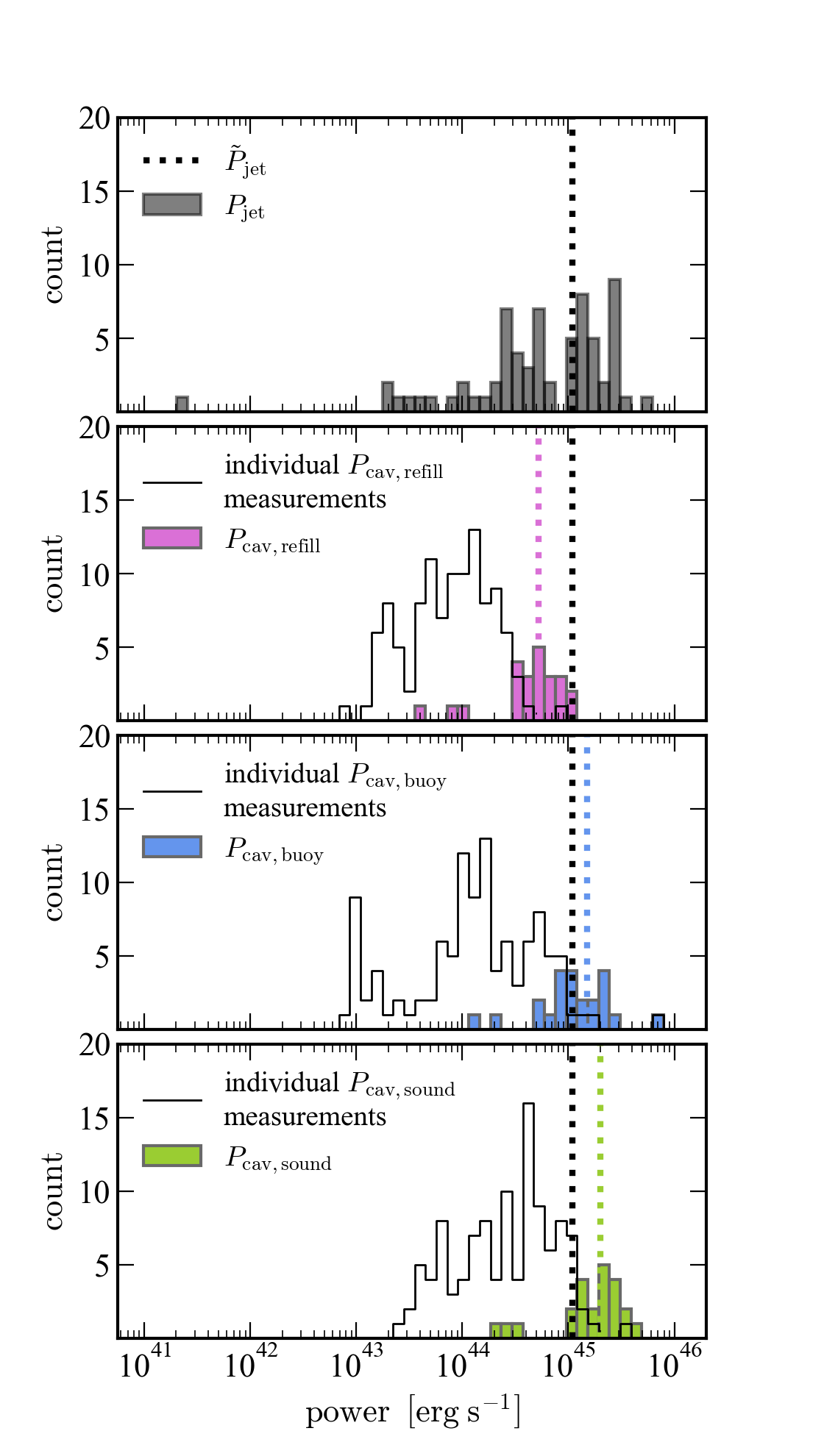}
	\caption{Histograms comparing the intrinsic jet power (top panel) with the cavity-estimated jet power obtained using three different timescales: the refill timescale (second panel), buoyancy timescale (third panel), and sound crossing timescale (bottom panel). Coloured histograms correspond to cavity measurements summed at each epoch, and black histograms show individual cavity measurements separately. Dotted black lines mark the mean intrinsic jet power in all panels; dotted coloured lines indicate the mean cavity-estimated power for each timescale. Among the three timescales, the refill timescale yields the lowest mean cavity power and the sound crossing timescale the highest. The buoyancy timescale falls in between and most closely reproduces the intrinsic mean jet power.}
	\label{fig:histograms_all_timescales}
\end{figure}

In Fig.~\ref{fig:distribution_cavity_ages}, we show the distribution of the cavity timescales (refill, buoyancy and sound crossing) against the radial position of the cavities. The ordering of timescales is generally, from shortest to longest: sound crossing, buoyancy, and refill (see Eqs.~\ref{eq:t-sound}, ~\ref{eq:t-buoy} and ~\ref{eq:t-refill}). The overlap between buoyancy and refill timescales at radii above 40~kpc can be understood by computing the ratio of these quantities using Eqs.~\ref{eq:t-buoy} and ~\ref{eq:t-refill}:
\begin{equation}
    \frac{t_{\rm{buoy}}}{t_{\rm{refill}}} = \frac{R} {(ab)^{1/4}} \left(\frac{3C}{32a}\right)^{1/2},
\end{equation}
where $r = \sqrt{ab}$. Depending on the combination of radial position $R$ and semi-major and semi-minor axes $a$ and $b$, the ordering of $t_{\rm{buoy}}$ and $t_{\rm{refill}}$ can change, creating the scatter observed at $R > 40$~kpc.

In Fig.~\ref{fig:histograms_all_timescales}, we show the histograms of the true jet power (top) and that of cavity measurements using the three timescales: refill, buoyancy and sound crossing (bottom). Cavity powers have means of around $5 \times 10^{44}\, \rmn{erg} \, \rmn{s}^{-1}$, $1.3 \times 10^{45}\, \rmn{erg} \, \rmn{s}^{-1}$ and $2 \times 10^{45}\, \rmn{erg} \, \rmn{s}^{-1}$ for measurements using the refill, buoyancy, sound crossing timescales, respectively. We note that both the refill and buoyancy timescales rely on the velocity dispersion of the central galaxy to estimate the gravitational acceleration, as well as on the cavity dimensions, making them more uncertain than the sound crossing timescale, which depends only on the radial position of the cavity and the local ICM temperature --- both readily accessible from X-ray observations, and less uncertain.

\section{Using X-ray cavity identifications to estimate the radio power}\label{appendix:xray-identification-impact-radio}

\begin{figure}[ht]
	\centering
	\includegraphics[width=1\columnwidth]{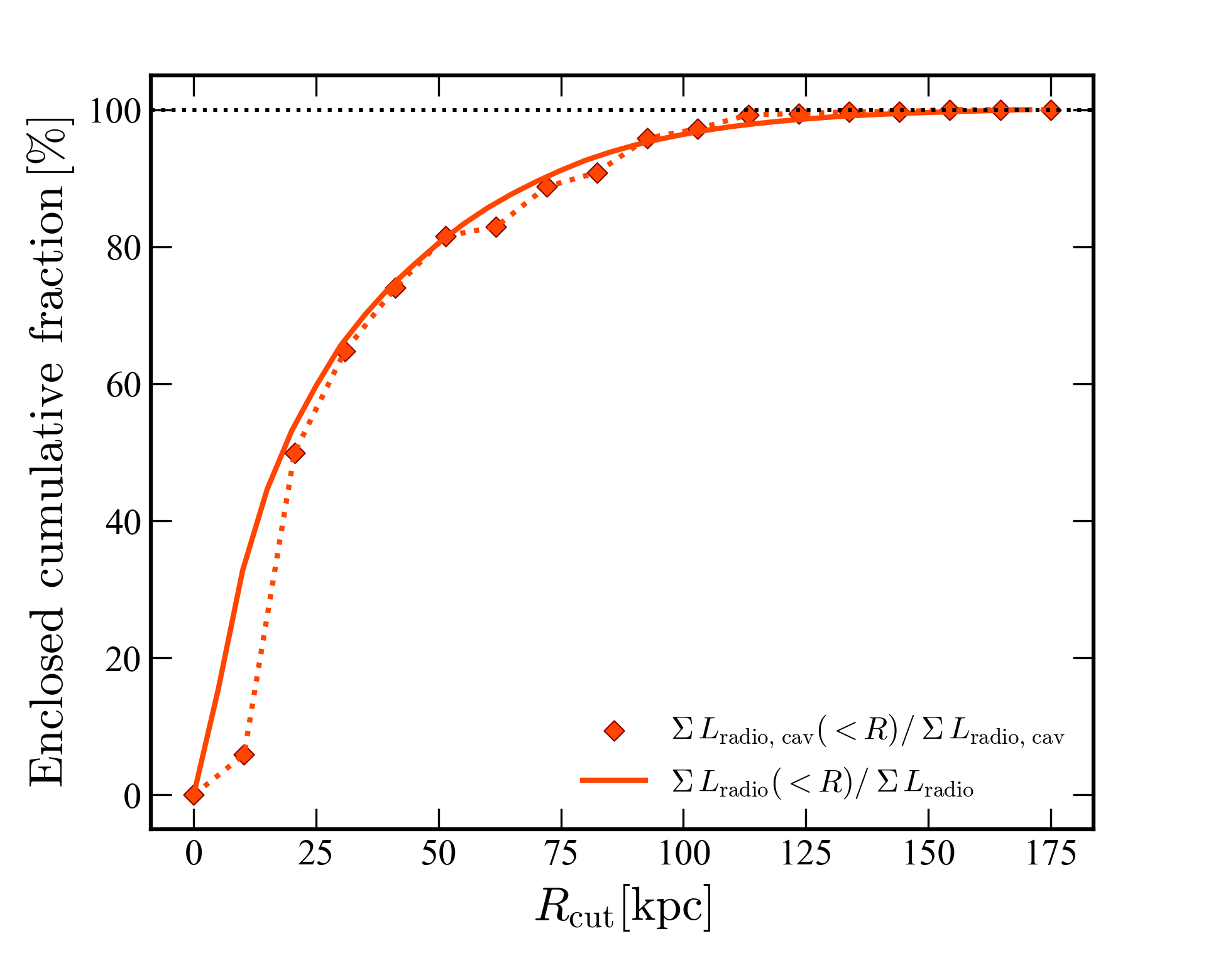}
	\caption{Time-averaged cumulative radial profiles of the enclosed total bolometric radio luminosity (solid red) and cavity-estimated radio luminosity (diamonds, dotted red line), each normalised to their respective total values. Each profile includes all epochs at which the measurement is made. The curves reach unity at the image boundary by construction.}
	\label{fig:cumulative_fraction_rad_prof}
\end{figure}

Here, we show the impact of using X-ray cavity identification to extract the counterpart radio emission. Indeed, rather than perform a separate identification for radio lobes, we extract radio information from the areas of cavities identified solely in the X-ray. Figure~\ref{fig:cumulative_fraction_rad_prof} shows the enclosed cumulative fraction of true radio and cavity-estimated powers including all epochs at which measurements are performed: at the output frequency (${\sim}15$~Myr) for the true radio power, versus every 50~Myr for the cavity-estimated radio power. Overall, 80~\% of the total radio luminosity is contained within the central 50~kpc. X-ray cavity based identifications are able to recover the underlying radio luminosity accurately, although they slightly underpredict it at radii below 25~kpc.

\section{The impact of radial cuts on the measured relation}\label{appendix:radial-position}

\begin{figure}[ht]
	\centering
	\includegraphics[width=1.\columnwidth]{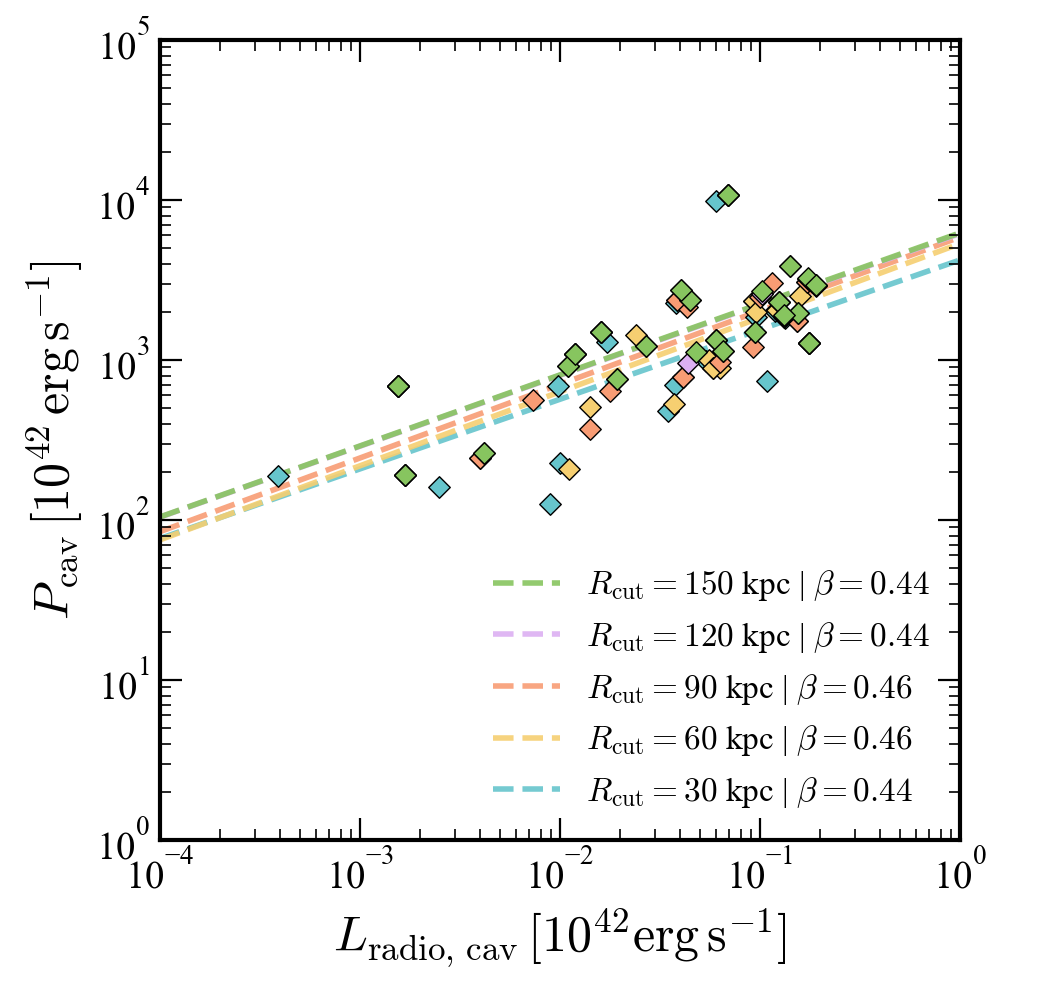}
	\caption{Relation between cavity-estimated jet and radio powers for different radial cuts, to investigate the impact of our simulated cavities being identified out to larger radii than is typically possible in observational samples. For a given radial cut, each data point corresponds to a single epoch and is obtained by summing the powers of all cavities with centres within that radius. The logarithmic slope estimated with linear regression is largely insensitive to the choice of radial cut, varying only between $0.44 \leq \beta \leq 0.46$.}
	\label{fig:measured_relation_radial_cuts}
\end{figure}

In Sect.~\ref{sec:results:relations-jet-radio-powers}, we estimate the relation between cavity-estimated jet and radio powers. The detectability of X-ray cavities and radio bubbles in galaxy clusters is expected to be higher closer to the centre \citep{Ensslin2002}. Our simulations do not display this observational bias as strongly which allows us to identify cavities at larger radii than usually possible in such systems. To check the influence of this bias on our measured logarithmic slope, we perform consecutive radial cuts on our cavity sample and perform linear regression at each step. Specifically, performing a radial cut at 30~kpc consists of excluding any cavities with centres $R > 30$~kpc when summing cavity measurements at a single epoch to compute the total cavity power $P_{\rmn{cav}}$ and the total bolometric radio power $L_{\rmn{radio \,cav}}$. Each data point in Fig.~\ref{fig:measured_relation_radial_cuts} hence corresponds to a single epoch where all cavities detected below the chosen radial cut have been included. These radial cuts have nearly no effect on the measured slope, which varies between $0.44 \leq \beta \leq 0.46$. This also confirms that our analysis using cavity measurements at a large range of radii -- therefore including contributions from individual cavities at different stages of their evolution in their buoyant rise -- does not impact the measured slope, and is not the main effect leading to averaging of cavity powers.

\section{Relations between cavity-estimated radio and jet powers against their underlying counterpart}\label{appendix:relations-cavity-true}

\begin{figure}
	\centering
	\includegraphics[width=1.\columnwidth]{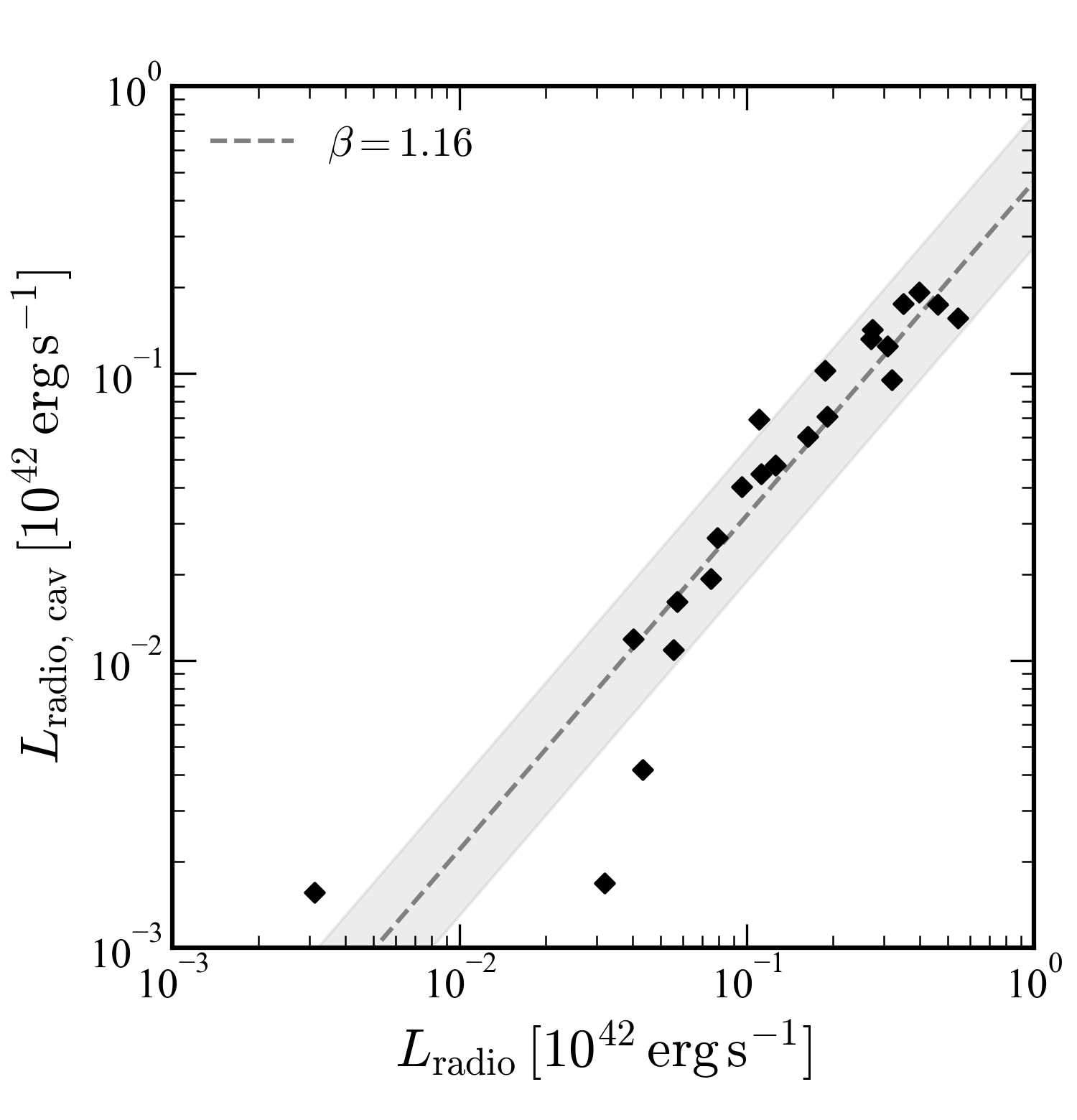}
	\caption{Relation between the cavity-estimated bolometric radio luminosity against the true, total radio power. The grey shaded region indicates the 1$\sigma$ scatter of the data about the best-fit relation. The slightly super-linear slope of $\beta = 1.16$ confirms that cavity-estimated radio powers are reliable tracers of the underlying radio power.}
	\label{fig:relation_Lrad_vs_Lrad_cav}
\end{figure}

\begin{figure}
	\centering
	\includegraphics[width=1.\columnwidth]{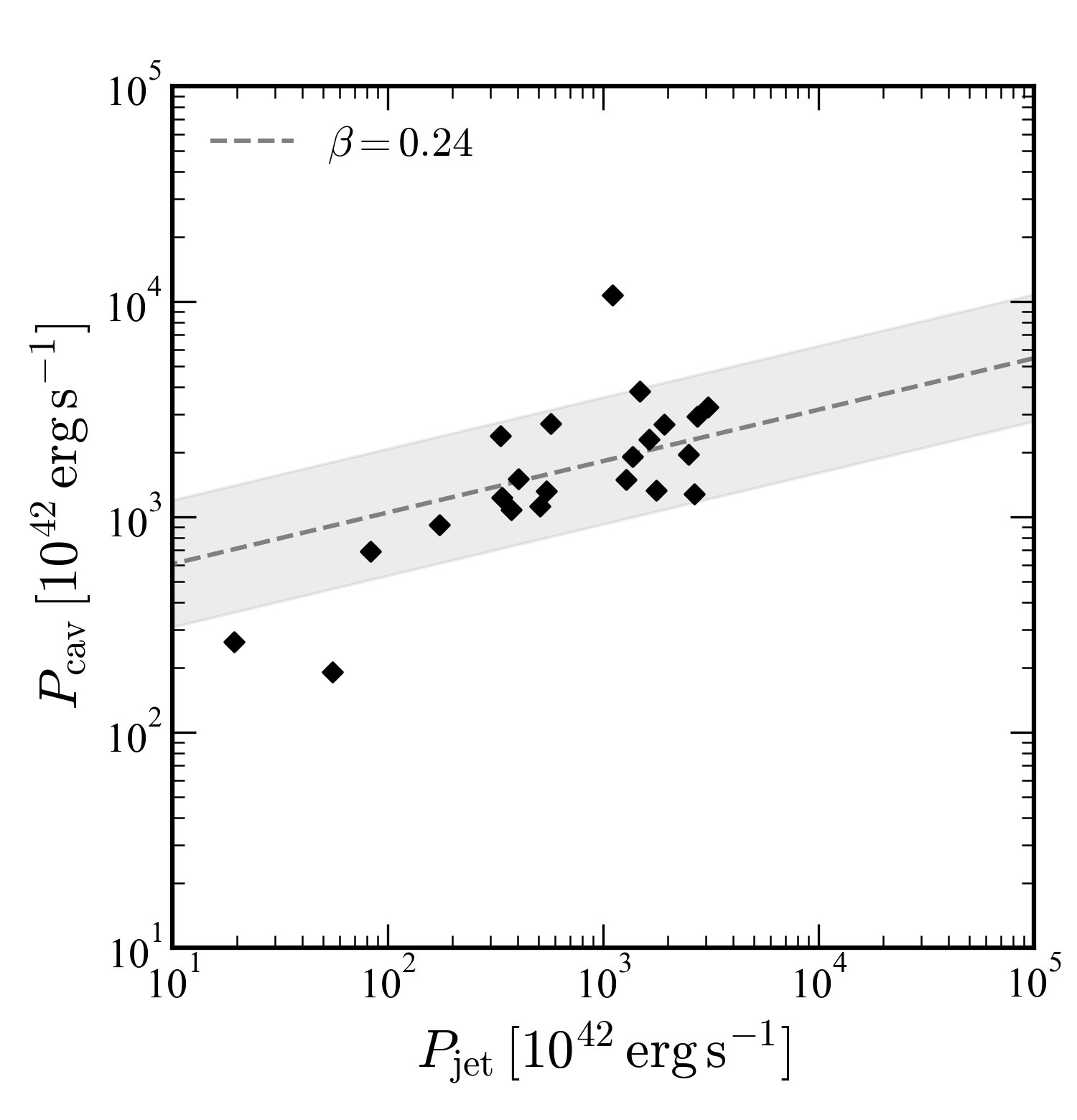}
	\caption{Relation between the cavity-estimated jet power against the true jet power. The grey shaded region indicates the 1$\sigma$ scatter of the data about the best-fit relation. The slope of $\beta = 0.24$ indicates that cavity powers are unreliable tracers of the underlying jet power due to averaging over larger timescales than the intrinsic variability of the jet.}
	\label{fig:relation_Pcav_vs_Pjet}
\end{figure}

In Figs.~\ref{fig:relation_Lrad_vs_Lrad_cav} and \ref{fig:relation_Pcav_vs_Pjet}, we present the relations between the intrinsic jet and radio powers and their respective cavity-estimated measurements. We note that the cavity-estimated jet and radio powers are corrected with the factors given in Eq.~\eqref{eq:correction_factors} such that they predict the average intrinsic quantities accurately (this has no impact on the measured slope).

This allows us to confirm the impact of averaging timescales on the regression slope. Due to cavity-estimated radio powers following the fluctuations of the underlying radio power accurately (see Fig.~\ref{fig:time_evolution_true_vs_measured_quantities}), we obtain a logarithmic slope of $\beta = 1.16$ which is close to, albeit slightly larger than unity. This indicates that cavity measurements trace the underlying radio power generally well, although some of the total underlying radio emission is missed in the central 25~kpc (see Fig.~\ref{fig:cumulative_fraction_rad_prof}) which could explain the logarithmic slope departing slightly from unity. 

The large smoothing timescale of cavity-estimated jet powers is visible in Fig.~\ref{fig:time_evolution_true_vs_measured_quantities}, with cavity powers not tracing the strong fluctuations of the underlying intrinsic jet power. This is reflected in Fig.~\ref{fig:relation_Pcav_vs_Pjet}, which yields a logarithmic slope of $\beta = 0.24$, making cavity-estimated jet powers poor tracers of the fluctuations of the true jet power. This is because cavities are inflated over timespans during which the underlying jet power fluctuates: cavity measurements are unable to capture this variability, and rather capture an average of these fluctuations in a single cavity measurement.

\end{appendix}

\end{document}